%% file: main.tex
\pdfoutput=1

\documentclass[10pt,twocolumn,letterpaper]{article}

\usepackage[pagenumbers]{cvpr} 

\usepackage{silence}
\usepackage{amsmath}
\DeclareMathOperator*{\argmin}{arg\,min}
\usepackage{array}
\usepackage{calc}

\providecommand{\tightlist}{\setlength{\itemsep}{0pt}\setlength{\parskip}{0pt}}
\newcommand{\sitablehead}[1]{\textbf{#1}}
\newcommand{\sitabletexthead}[1]{\textbf{\shortstack[c]{#1}}}
\makeatletter
\g@addto@macro\normalsize{%
  \setlength{\abovedisplayskip}{6pt plus 2pt minus 2pt}%
  \setlength{\belowdisplayskip}{6pt plus 2pt minus 2pt}%
}
\makeatother

\usepackage{microtype}
\definecolor{cvprblue}{rgb}{0.21,0.49,0.74}
\usepackage[pagebackref,breaklinks,colorlinks,allcolors=cvprblue]{hyperref}

\def\confName{CVPR}
\def\confYear{2027}

\title{CaLM: A Couinaud-aware Liver Model via Global--Regional Factorization and Multi-Landmark Perihepatic Control}

\author{
Duojie Chen \quad Yunhao Liu \quad Junhan Liu \quad Yufei Xu \quad Jing Zhang\\
School of Computer Science, Wuhan University, Wuhan, China\vspace{-0.8em}
}

\makeatletter
\ifdefined\patchcmd
\fi
\makeatother

\begin{document}
\maketitle

\begin{abstract}

Intraoperative guidance and robotic perception require an up-to-date model of the patient’s entire liver, yet only part of its surface is typically observed during surgery. Inconsistent anatomical correspondence across patients makes segment-specific variation difficult to learn, while coupled shape parameters make it difficult to fit an observed segment without deforming its neighbors. We introduce CaLM (Couinaud-aware Liver Model), a liver-centered parametric anatomy model for whole-liver reconstruction and independent control of individual Couinaud segments. Semantic-aware deformable mesh registration (SA-DMR) establishes a shared mesh topology with consistent Couinaud labels across patients. On this mesh, CaLM first learns deformation modes confined to individual segments, then models global shape and residual detail from the remaining variation. CaLM represents vessel and bone poses relative to the liver and models gallbladder attachment separately from intrinsic shape. A joint population prior captures correlations among liver shape parameters to infer unobserved anatomy from sparse observations. On CT-derived surfaces from 1,323 held-out patients, with 10\% of vertices observed, the joint prior achieves an RMSE of 5.06 mm in unobserved regions, compared with 10.32 mm for a diagonal prior. For targeted updates, fitting only the seven parameters of a selected segment reduces its RMSE from 10.31 mm for the unadjusted template to 4.72 mm while leaving all vertices outside that segment fixed. With 150 shape parameters in each model, full-surface RMSE is 2.57 mm for CaLM and 2.33 mm for whole-liver PCA. The code and model will be made publicly available at \url{https://github.com/MiliLab/CaLM}.

\end{abstract}

\section{Introduction}
\label{sec:introduction}

\begin{figure}[!t]
    \centering
    \includegraphics[width=\columnwidth]{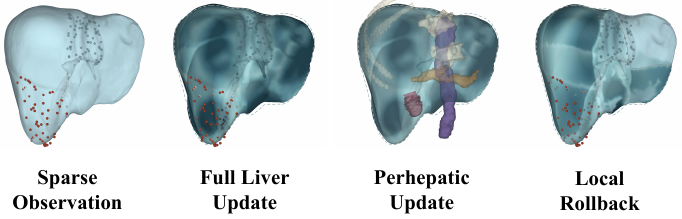}
    \caption{Updating a learned liver shape model from sparse observations (red dots). \textbf{Full liver update:} the joint prior propagates the observation to the whole liver. \textbf{Perihepatic update:} surrounding structures are updated separately. \textbf{Local rollback:} the update is kept near the observation and withdrawn in the far field.}
    \label{fig:overview}
\end{figure}

Patient-specific liver models provide an anatomical reference for surgical planning, image guidance, and robotic perception~\cite{banchini20243,fukumitsu2023impact,valls2023patient,bi2026autonomous}.
During surgery, guidance relies on an up-to-date model of the whole liver, yet the available observations are often limited to a surface patch or a few ultrasound slices~\cite{labrunie2022automatic,gobl2017acoustic,zhang2026same}.
The Couinaud scheme divides the liver into eight functional segments according to their vascular anatomy and provides a clinical reference for planning resections~\cite{cuinaud1954lobes,pauli2012handy,fasel2013concepts,d2025patient}.
When an observation covers a single segment, it can serve two purposes. To estimate the shape of the whole liver, the model can draw on population-level correlations to infer the shape of unseen regions. A local correction (Figure~\ref{fig:overview}) should leave every vertex outside the observed segment fixed.

\begin{figure*}[t]
\centering
\includegraphics[width=\textwidth,keepaspectratio]{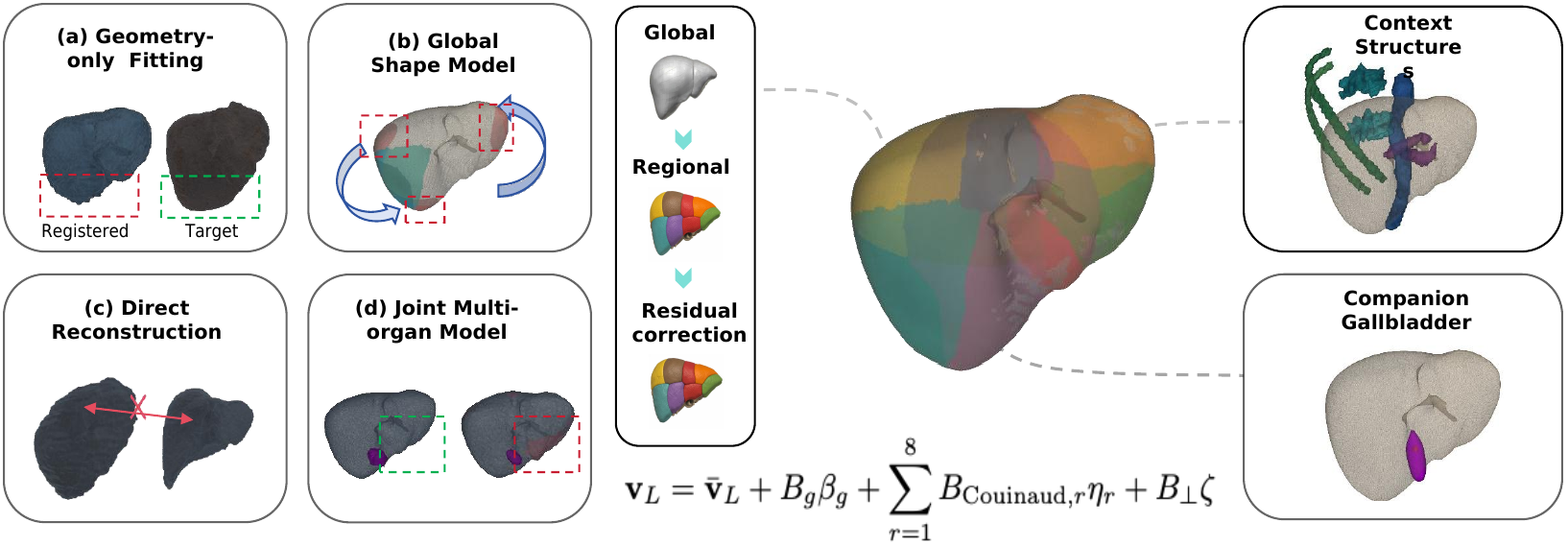}
\caption{\textbf{Overview of CaLM.}
The left panels show four limitations of existing liver models. SA-DMR fits a common Couinaud-labelled template to independently reconstructed CT surfaces. CaLM separates global, regional, and residual variation, supports segment-specific updates from partial observations, and assigns distinct parameters to surrounding structures.}
\label{fig:calm-overview}
\end{figure*}

\begin{figure*}[t]
\centering
\includegraphics[width=0.98\textwidth]{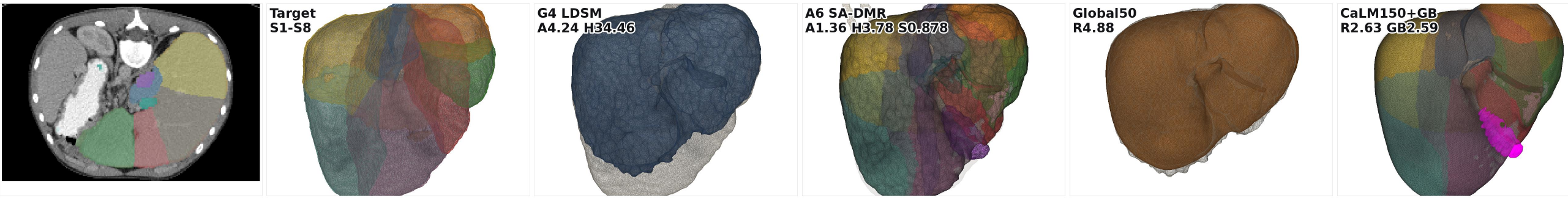}
\caption{Representative pipeline comparison: CT input, SA-DMR vs.\ geometry-only LDSM-style registration, and Global-PCA vs CaLM reconstruction. SA-DMR maps the CT-derived surface to the fixed-topology Couinaud host, on which CaLM's global, regional, and residual factors reconstruct the liver.}
\label{fig:ct-to-sadmr-comparison}
\end{figure*}

Learning how a Couinaud segment varies across patients requires identifying the same segment on every training surface. Direct reconstruction recovers an individual patient's liver surface, but independently reconstructed surfaces do not inherently share a mesh topology or vertexwise segment correspondence (Figure~\ref{fig:calm-overview}c)~\cite{raju2022deep}. Registration brings surfaces into geometric alignment, yet surface agreement alone does not ensure that corresponding vertices belong to the same Couinaud segment (Figure~\ref{fig:calm-overview}a)~\cite{iyer2025mesh2ssm++,adams2026point2ssm++}. Even when the observed segment is correctly identified, fitting a global shape mode to it can move neighboring segments because the mode extends across their boundaries (Figure~\ref{fig:calm-overview}b)~\cite{lamecker2002statistical,hefny2015liver,delavari2018anatomical,raju2022deep}. A model for sparse observations must therefore let a segment inform estimates of its neighbors while still allowing it to be adjusted on its own.

We designed CaLM (Couinaud-aware Liver Model) around this distinction. Its deformation modes determine which vertices a local correction can move, while its population prior captures correlations between regions (Figure~\ref{fig:calm-overview}). To learn segment-specific modes, we first use SA-DMR (Semantic-Aware Deformable Mesh Registration) to fit a common template to CT-derived liver surfaces so that each template vertex retains its Couinaud label across patients (Figure~\ref{fig:ct-to-sadmr-comparison}). On this template, CaLM learns modes confined to individual segments, then models the remaining variation with global and residual modes. Restoring a segment's coefficients reverses its local deformation. A joint population prior captures how the segment, global, and residual coefficients covary across patients. Through this prior, observations of one segment can inform estimates of another's shape, while a correction to a segment's own coefficients stays confined to that segment.

CaLM extends selective updating to perihepatic anatomy by giving each surrounding structure its own parameters relative to the liver. This addresses a limitation of multi-organ models with shared shape parameters, in which fitting one structure can displace another (Figure~\ref{fig:calm-overview}d)~\cite{okada2008construction,shetty2023boss,cerrolaza2015automatic,khan2023statistical,iyer2023statistical}. For vessels and bones, a six-dimensional pose offset lets CaLM refine each structure's position and orientation relative to the liver. For the gallbladder, separate parameters describe its attachment to the liver and its intrinsic shape. With the liver held fixed, fitting eight gallbladder surface points reduces Chamfer distance from 12.38\,mm under the liver-conditioned prior to 7.05\,mm.

Our contributions are threefold.

\noindent\textbf{(a)} We introduce CaLM, a liver-centered parametric model that first learns deformation modes confined to individual Couinaud segments, then models global liver shape and residual detail from the remaining variation. With 150 shape parameters in each model, full-surface RMSE is 2.57\,mm for CaLM and 2.33\,mm for whole-liver PCA.

\noindent\textbf{(b)} We use a joint population prior to estimate unobserved liver shape from sparse observations. With 10\% of surface vertices observed, RMSE in unobserved regions is 5.06\,mm with the joint prior and 10.32\,mm with a diagonal prior. For a targeted update, fitting only the selected segment's seven coefficients reduces its RMSE from 10.31\,mm for the unadjusted template to 4.72\,mm while leaving every vertex outside that segment fixed.

\noindent\textbf{(c)} We develop SA-DMR to fit a common Couinaud-labelled template to CT-derived liver surfaces, producing a cohort of 8,481 meshes with shared topology and vertex labels. On the 1,000-case registration benchmark, Couinaud label agreement on the liver surface is 84.72\% with SA-DMR and 81.31\% with geometry-only registration.

\section{Related Work}

\noindent\textbf{Statistical Shape Models and Anatomical Factorization:}

Anatomical shape models differ in the structures their parameters can control. CT-based liver PCA models describe variation across the whole organ~\cite{lamecker2002statistical}. Subsequent work has modeled larger shape differences~\cite{foruzan2014capturing}, used statistics on $\mathrm{SE}(3)$~\cite{hefny2015liver}, and learned implicit shape representations~\cite{raju2022deep}. A whole-liver shape coefficient can influence several Couinaud segments at once. Multi-organ models make finer distinctions through hierarchies of anatomical structures~\cite{cerrolaza2015automatic}, separate subspaces for variation within and between organs~\cite{khan2023statistical}, or explicit models of shared boundaries~\cite{iyer2023statistical}. Liver atlases likewise model the liver, gallbladder, and vessels jointly~\cite{okada2008construction}. Parametric body models separate pose from shape~\cite{loper2015smpl,park2025atlas} and relate internal anatomy to whole-body shape~\cite{shetty2023boss} or body pose~\cite{guo2022smpl}. These models factor variation across bones, whole organs, or their interfaces. Sparse localized deformation components~\cite{neumann2013sparse} also learn spatially localized modes, but their supports are found from data, whereas CaLM fixes each mode to a Couinaud segment. CaLM applies anatomical factorization within the liver, giving each Couinaud segment its own deformation modes on a shared mesh.

\noindent\textbf{Anatomical Correspondence and Couinaud Semantics:}

Learning how a given liver segment varies across patients requires corresponding surface points to retain the same segment identity. Geometric registration aligns surfaces~\cite{besl1992method,myronenko2010point}, while learned methods estimate correspondence by deforming a template~\cite{iyer2025mesh2ssm++} or learning corresponding points across shapes~\cite{adams2026point2ssm++}. Incorporating anatomical subdivisions can improve liver registration~\cite{delavari2018anatomical}, but close surface alignment alone does not establish that matched points belong to the same Couinaud segment. Segmentation addresses the complementary task of assigning segment identity within a patient, using multi-level atlases~\cite{okada2007automated}, direct prediction~\cite{xie2023deep}, or vessel-based partitioning~\cite{lebre2019automatic}. SA-DMR brings the two tasks together by using Couinaud labels during registration so that each vertex of a common template represents the same segment across patients.

\noindent\textbf{Sparse Observation and Conditional Shape Inference:}

A Gaussian shape prior can predict unseen anatomy from partial observations and quantify uncertainty in that prediction~\cite{albrecht2013posterior,blanc2012confidence}. For the liver, one approach fits a population shape model to sparse image evidence~\cite{florin2007liver}, a point cloud~\cite{bernard2017shape}, or a visible surface patch~\cite{foti2020intraoperative}. Image-based methods estimate shape from ultrasound sweeps~\cite{sivayogaraj2024liverusrecon} or a single X-ray projection~\cite{nakao2021igcn,wijesinghe2026deepmotionnet}. Biomechanical models use surface and ultrasound measurements to constrain liver deformation~\cite{heiselman2020intraoperative,yang2026localglobal}. When a surface patch constrains whole-organ shape parameters, fitting the patch can also move distant regions. This coupling is useful for completion but limits the ability to correct a single segment in isolation. CaLM retains statistical coupling through a joint prior over global, segment, and residual coefficients, so observations of one segment can inform estimates of another. For a targeted edit, only the selected segment's coefficients are adjusted, confining displacement to that segment.

\section{Method}

\subsection{CaLM State: A Liver-Centered Anatomical Representation}
\label{sec:calm_state}

CaLM gives each anatomical role its own parameter group (Figure~\ref{fig:calm-overview}): per-Couinaud-segment shape, global liver shape, residual detail, and the perihepatic structures are modeled separately. To make these groups comparable across patients, every patient must live in one shared coordinate system. SA-DMR builds this system by registering a canonical Couinaud-labelled template onto each CT mesh (Figure~\ref{fig:ct-to-sadmr-comparison}), preserving template connectivity and vertex labels. Canonical alignment removes rotation, translation, and scale to express all meshes in liver-centered coordinates.

The state of one patient is

\begin{equation}
\Theta_{\mathrm{CaLM}}
=
\left(
\Theta_{\mathrm{sim}},
\Theta_L,
\Theta_{\mathrm{CTX}},
\Theta_{\mathrm{GB}}^{\mathrm{att}},
\Theta_{\mathrm{GB}}^{\mathrm{shape}}
\right),
\label{eq:calm-state}
\end{equation}
where $\Theta_{\mathrm{sim}}$ controls the common placement of all structures in CT or world coordinates, separating global placement from local anatomical variation. $\Theta_L$ contains the liver parameters for Couinaud-segment variation, global morphology, and residual shape details. $\Theta_{\mathrm{CTX}}$ holds a compact liver-relative parameter for each member of the context set $\mathcal{C}$, including the portal venous system, inferior vena cava, ribs, and spine. The gallbladder uses two dedicated parameter groups: $\Theta_{\mathrm{GB}}^{\mathrm{att}}$ describes its attachment and contact with the liver, while $\Theta_{\mathrm{GB}}^{\mathrm{shape}}$ describes its intrinsic size and shape.

For a fixed patient state $\Theta_{\mathrm{CaLM}}$, the forward mappings below determine a single canonical anatomy. The liver is generated first and acts as the central host; the surrounding structures and the gallbladder are then defined relative to it. The concrete form of each mapping is given for the liver in Sec.~\ref{sec:calm-liver} and for the perihepatic structures in Sec.~\ref{sec:perihepatic}:
\begin{equation}
\begin{aligned}
\mathbf{V}_L^{\mathrm{can}}
&= \mathcal{F}_L(\Theta_L),\\
\mathbf{X}_m^{\mathrm{can}}
&= \mathcal{F}_{\mathrm{CTX},m}\!\left(
\Theta_{\mathrm{CTX}}^m\right),\\
\mathbf{G}_{\mathrm{GB}}^{\mathrm{can}}
&= \mathcal{F}_{\mathrm{GB}}\!\left(\mathbf{V}_L^{\mathrm{can}},
\Theta_{\mathrm{GB}}^{\mathrm{att}},\Theta_{\mathrm{GB}}^{\mathrm{shape}}\right).
\end{aligned}
\label{eq:calm-canonical-forward}
\end{equation}
Each $\mathbf{X}_m^{\mathrm{can}}$ is a vessel or bone mesh placed independently by its liver-relative transform $\Theta_{\mathrm{CTX}}^m$.

The canonical structures form the tuple $\mathcal{A}^{\mathrm{can}}=(\mathbf{V}_L^{\mathrm{can}},\{\mathbf{X}_m^{\mathrm{can}}\}_{m\in\mathcal{C}},\mathbf{G}_{\mathrm{GB}}^{\mathrm{can}})$. The shared transform $\Theta_{\mathrm{sim}}$ maps this tuple to world coordinates,
\begin{equation}
\mathcal{A}^{\mathrm{world}}
= \mathcal{T}_{\mathrm{sim}}\!\left(\mathcal{A}^{\mathrm{can}};\,\Theta_{\mathrm{sim}}\right),
\label{eq:calm-world}
\end{equation}
where $\mathcal{A}^{\mathrm{world}}=(\mathbf{V}_L^{\mathrm{world}},\{\mathbf{X}_m^{\mathrm{world}}\}_{m\in\mathcal{C}},\mathbf{G}_{\mathrm{GB}}^{\mathrm{world}})$. Here $\Theta_{\mathrm{sim}}$ is a single global similarity transform applied to all structures together, so their relative geometry is preserved.

\subsection{SA-DMR: Couinaud-Aware Topology Transfer}
\label{sec:sa-dmr}

CaLM requires the same template vertex to represent the same Couinaud region across patients. Geometry-only registration may closely fit the target surface while letting vertices move across regional boundaries (Figure~\ref{fig:calm-overview}). To address this issue, we propose SA-DMR, which transfers both the fixed template topology and its per-vertex Couinaud ownership to each case.

We start from a canonical liver mesh $\mathcal{T}=(\bar{\mathbf V}_0,\mathbf F,\boldsymbol{\ell})$, where $\bar{\mathbf V}_0\in\mathbb{R}^{N\times 3}$ holds the $N$ template vertices, $\mathbf F$ is the fixed triangulation, and $\boldsymbol{\ell}\in\{1,\ldots,8\}^{N}$ assigns each vertex to a Couinaud segment. These template quantities are fixed across patients. For a reconstructed liver surface $\mathbf Y_i$ with volumetric Couinaud masks $\mathbf M_i$, SA-DMR yields
\begin{equation}
\mathbf V_i^{*}
=
\operatorname{SA\text{-}DMR}
\left(
\mathbf Y_i,\mathbf M_i;\mathcal T
\right),
\label{eq:sadmr}
\end{equation}
where $\mathbf V_i^{*}$ fits the patient's liver surface and retains the template triangulation $\mathbf F$ and vertex labels $\boldsymbol{\ell}$.

The pipeline is a chain of accepted updates:
\begin{equation}
\mathbf V_i^{\mathrm{coarse}}
\!\rightarrow\!
\mathbf V_i^{\mathrm{geo}}
\!\rightarrow\!
\mathbf V_i^{\mathrm{sem}}
\!\rightarrow\!
\mathbf V_i^{\mathrm{polish}}
\!\rightarrow\!
\mathbf V_i^{*},
\label{eq:sadmr-chain}
\end{equation}
where $\mathbf V_i^{\mathrm{coarse}}$ is a rigid ICP alignment~\cite{besl1992method} and $\mathbf V_i^{\mathrm{geo}}$ is an LDSM-style deformable geometric fit~\cite{nakao2021statistical}. The semantic stage is what distinguishes SA-DMR: it samples the volumetric Couinaud masks along the local inward surface normal into per-point segment probabilities, so that an interior vertex matches only within its own segment and a boundary vertex only to the corresponding boundary, yielding $\mathbf V_i^{\mathrm{sem}}$; the polishing stage then removes the remaining local surface error. Each update is accepted only when the surface fit and mesh quality remain valid. Implementation details and ablations, including LDSM versus nearest-neighbour correspondence, are provided in the supplementary material.

The registered meshes share the template's connectivity, vertex indices, and Couinaud labels. At each index, the fitted vertex position can vary across patients while its segment label stays fixed. We learn each segment's modes from the vertices with its label.

\subsection{CaLM-Liver: Global--Regional--Residual Factorization}
\label{sec:calm-liver}
We collect the segment-specific, global, and residual liver shape coefficients in
\begin{equation}
\Theta_L =
\left(\boldsymbol{\eta}, \boldsymbol{\beta}_g, \boldsymbol{\zeta}\right),
\qquad
\boldsymbol{\eta} =
\left[\boldsymbol{\eta}_1^\top, \ldots,
      \boldsymbol{\eta}_8^\top\right]^\top,
\label{eq:liver-parameters}
\end{equation}
where $\boldsymbol{\eta}$ collects the shape coefficients for all eight
Couinaud segments and $\boldsymbol{\eta}_r$ denotes the coefficients for
segment $r$. Each entry of $\boldsymbol{\eta}_r$ weights a deformation
mode learned for that segment. The global coefficients $\boldsymbol{\beta}_g$
describe whole-liver morphology, and $\boldsymbol{\zeta}$ captures residual
surface detail.

Given $\Theta_L$, the complete liver surface in the canonical space is generated as
\begin{equation}
\mathbf V_L^{\mathrm{can}}
=
\mathcal F_L(\Theta_L)
=
\bar{\mathbf V}_L
+
B_{\mathrm{couinaud}}\boldsymbol{\eta}
+
B_g\boldsymbol{\beta}_g
+
B_{\mathrm{res}}^{\perp}\boldsymbol{\zeta}.
\label{eq:calm-liver-forward}
\end{equation}
The segment basis is the concatenation of the eight regional blocks,
\begin{equation}
B_{\mathrm{couinaud}}
=
\left[
B_{\mathrm{couinaud},1},
\ldots,
B_{\mathrm{couinaud},8}
\right].
\end{equation}
The mean surface $\bar{\mathbf V}_L$ defines the canonical liver. Each block $B_{\mathrm{couinaud},r}$ is strictly supported on segment $r$: it is nonzero only on the vertices labelled $r$, so changing $\boldsymbol{\eta}_r$ moves segment $r$ and nothing else. The global basis $B_g$ changes the overall liver morphology while remaining diffuse; no global column may concentrate its energy on a single segment. The block $B_{\mathrm{res}}^{\perp}$ restores the geometric variation not explained by the first two groups. The mean shape and basis blocks are learned from the training cohort and shared across patients. In our implementation, $\boldsymbol{\eta}$, $\boldsymbol{\beta}_g$, and $\boldsymbol{\zeta}$ contain 56, 50, and 44 coordinates, respectively, with seven parameters per Couinaud segment.

For each aligned training mesh, we compute vertex displacements from the cohort mean $\bar{\mathbf V}_L$. Within each Couinaud segment, we perform weighted PCA on these displacements, retain the seven leading modes, and set their entries outside the segment to zero. We learn these modes first because subtracting the projection of a local mode onto an existing whole-liver mode can introduce displacement beyond the segment boundary. Together, the 56 modes across the eight segments account for 80.1\% of the cohort's shape variance. We learn diffuse global modes from the displacements left after the segment contribution is removed, then fit residual modes to the variation left by both groups. The supplementary material gives the training details and the ordering ablation.

The resulting subspaces are mutually orthogonal under the mesh mass matrix $M_3=M\otimes I_3$, where $M$ is the diagonal lumped mass matrix of the canonical mesh. Each weight applies to all three coordinates.
\begin{equation}
B_a^\top M_3 B_b = 0,\quad a\neq b,
\label{eq:liver-direct-sum}
\end{equation}
where $a,b\in\{\mathrm{couinaud},g,\mathrm{res}\}$.

Each displacement in the modeled liver shape space therefore has a unique decomposition into segment, global, and residual components. Orthogonality is a property of these displacement fields. Their coefficients can still covary across patients, so the shape of one segment can inform an estimate of another even though changing $\boldsymbol{\eta}_r$ alone moves only vertices of segment $r$.

\subsection{Role-Specific Perihepatic States and Patient Fitting}
\label{sec:perihepatic}

The three perihepatic states in Sec.~\ref{sec:calm_state} describe liver-relative context pose, gallbladder attachment, and intrinsic gallbladder shape.

\paragraph{Liver-relative context modules.}
The context set $\mathcal C$ comprises the portal vein (PV), the inferior vena cava (IVC), the 8th and 9th ribs (R8, R9), and the 10th and 12th thoracic vertebrae (T10, T12); we use these abbreviations throughout. These structures provide anatomical references around the liver for downstream planning and perception, but modeling their complete geometry is unnecessary for this role and particularly difficult for vessels, whose branching patterns vary substantially across patients. We therefore use a fixed proxy shape for each structure and model only its pose relative to the liver.

The context parameter group holds one six-dimensional residual pose per module,
\begin{equation}
\Theta_{\mathrm{CTX}} = \left\{\Delta\boldsymbol{\xi}_m
= \left[\Delta\mathbf t_m^\top,\,\Delta\boldsymbol{\omega}_m^\top\right]^\top
\in\mathbb R^6\right\}_{m\in\mathcal C},
\label{eq:ctx-set}
\end{equation}
where $\Delta\mathbf t_m$ and $\Delta\boldsymbol{\omega}_m$ are the residual translation and rotation of module $m$. A fixed proxy $\bar{\mathbf X}_m$ and a learned liver-relative mean pose $\bar{\mathbf T}_{L\rightarrow m}$ give the canonical mesh
\begin{equation}
\mathbf X_m^{\mathrm{can}}
=
\mathcal T
\left(
\bar{\mathbf X}_m;\,
\bar{\mathbf T}_{L\rightarrow m}\,
\operatorname{Exp}
\left(
\widehat{\Delta\boldsymbol{\xi}}_m
\right)
\right),
\label{eq:context-forward}
\end{equation}
where $\mathcal T(\mathbf X;\mathbf T)$ applies the rigid transform $\mathbf T$ to mesh $\mathbf X$, and $\operatorname{Exp}(\widehat{\Delta\boldsymbol{\xi}}_m)$ maps the 6D pose residual to a rigid transform via the matrix exponential. An unobserved module stays at its liver-relative mean pose $\bar{\mathbf T}_{L\rightarrow m}$. Observations update only its 6D residual $\Delta\boldsymbol{\xi}_m$, keeping the liver and other modules fixed.

\paragraph{Gallbladder companion state.}
The gallbladder requires a different representation. It lies in a fossa on the inferior liver surface, commonly near the junction of Couinaud segments S4 and S5, establishing a strong host-surface attachment, yet its shape, volume, and position relative to the liver vary substantially~\cite{nagral2005anatomy,senecail2000anatomic}. The liver thus identifies a plausible attachment region but does not determine millimeter-accurate placement or intrinsic shape. We therefore represent the gallbladder as a surface-hosted companion organ with separate attachment and shape states:
\begin{equation}
\begin{aligned}
\Theta_{\mathrm{GB}}^{\mathrm{att}} &= \left(a_A,\, \Delta\phi_{\mathrm{root}},\, \psi_{\mathrm{twist}},\, \boldsymbol{\chi}_A,\, \Delta_{\mathrm{gap}}\right),\\
\Theta_{\mathrm{GB}}^{\mathrm{shape}} &= \left(\mathbf s_{\mathrm{GB}},\, \boldsymbol{\beta}_{\mathrm{GB}}\right).
\end{aligned}
\label{eq:gb-parameters}
\end{equation}

The attachment coordinate $a_A=(f_A,\mathbf b_A)$ identifies a continuous point on the liver surface through a template face and barycentric coordinates; being embedded in the liver mesh, it moves consistently when the liver host deforms. The parameter $\boldsymbol{\chi}_A$ describes the extent and orientation of the liver--gallbladder contact footprint, while $\Delta\phi_{\mathrm{root}}$, $\psi_{\mathrm{twist}}$, and $\Delta_{\mathrm{gap}}$ refine the root orientation and the offset from the liver surface.

The intrinsic shape state is defined in a root-local frame: the explicit state $\mathbf s_{\mathrm{GB}}$ describes size and filling-related variation, while $\boldsymbol{\beta}_{\mathrm{GB}}$ represents the remaining intrinsic variation, including body curvature, distal bending, fundus variation, and local bulging. The complete gallbladder is generated as
\begin{equation}
\mathbf G_{\mathrm{GB}}^{\mathrm{can}}
=
\mathcal E_A
\left(
\mathbf V_L^{\mathrm{can}};\,
\Theta_{\mathrm{GB}}^{\mathrm{att}}
\right)
\left[
\mathcal G_{\mathrm{local}}
\left(
\Theta_{\mathrm{GB}}^{\mathrm{shape}}
\right)
\right],
\label{eq:gb-forward}
\end{equation}
where $\mathcal G_{\mathrm{local}}$ generates the root-local gallbladder shape and $\mathcal E_A$ embeds this shape at its attachment and contact region on the current liver surface.

Without gallbladder observations, a liver-conditioned population prior places the gallbladder within the expected fossa region, with size and shape at their population means,a plausible initialization rather than a patient-specific estimate. Gallbladder observations then refine its attachment, root orientation, contact region, size, and intrinsic shape, affecting only the gallbladder state and never the liver.

\paragraph{Patient-specific fitting.}
Let $\mathcal O$ denote the structures for which observations are available. CaLM fits only the parameter groups supported by these observations:
\begin{equation}
\widehat{\Theta}
=
\arg\min_{\Theta}
\sum_{s\in\mathcal O}
\left[
\lambda_s\,\mathcal D_s\!\left(\mathcal P_s(\Theta),\,\mathbf Y_s\right)
+\mathcal R_s(\Theta_s)
\right],
\label{eq:patient-fitting}
\end{equation}
where $\mathcal P_s(\Theta)$ generates structure $s$, $\mathbf Y_s$ is its observation, and $\lambda_s$ weights the data term $\mathcal D_s$ relative to the prior penalty $\mathcal R_s$. Fitting a context module updates its pose residual $\Delta\boldsymbol{\xi}_m$. Fitting the gallbladder updates its attachment and shape parameters with the liver held fixed. For example, to correct the surface of S5, we fit only its seven coefficients $\boldsymbol{\eta}_5$. The other seven segment blocks, the global and residual coefficients, and the patient pose retain their current values.

\subsection{Observation-Conditioned Posterior Inference}
  \label{sec:prior}

Several whole-liver shapes can agree with the same observed surface patch. To estimate the shape of unobserved regions, we learn how liver shape coefficients covary across patients. We project each training liver onto the fixed basis of Sec.~\ref{sec:calm-liver} to obtain one coefficient vector $\boldsymbol{\theta}_L=[\boldsymbol{\eta};\boldsymbol{\beta}_g;\boldsymbol{\zeta}]$ per patient. We fit a joint Gaussian prior $\mathcal N(\boldsymbol{\mu},\Sigma)$ to these vectors, retaining the covariances among the eight Couinaud segment blocks and the global and residual blocks.

Let $\mathcal O_L$ index the available liver observations, $o$ the liver coefficient blocks selected for direct fitting, and $u$ the remaining liver blocks. We estimate $\boldsymbol{\theta}_o$ using the data term of Eq.~\eqref{eq:patient-fitting} and the marginal prior $\mathcal N(\boldsymbol{\mu}_o,\Sigma_{oo})$,
\begin{equation}
\begin{split}
  \widehat{\boldsymbol{\theta}}_o
  = \;&
  \argmin_{\boldsymbol{\theta}_o}
  \sum_{s\in\mathcal O_L}
  \lambda_s\,\mathcal D_s\!\left(\mathcal P_s(\boldsymbol{\theta}_o),\,\mathbf Y_s\right) \\
  &+
  (\boldsymbol{\theta}_o-\boldsymbol{\mu}_o)^{\!\top}
  \Sigma_{oo}^{-1}
  (\boldsymbol{\theta}_o-\boldsymbol{\mu}_o),
\end{split}
\label{eq:posterior-fitting}
\end{equation}
where $\mathcal P_s$ evaluates the liver model at observation $s$. For whole-liver completion, we then estimate $\boldsymbol{\theta}_u$ by its conditional mean given the fitted value $\widehat{\boldsymbol{\theta}}_o$,
  \begin{equation}
  \widehat{\boldsymbol{\theta}}_u
  =
  \boldsymbol{\mu}_u+\Sigma_{uo}\Sigma_{oo}^{-1}(\widehat{\boldsymbol{\theta}}_o-\boldsymbol{\mu}_o).
  \label{eq:completion}
  \end{equation}
In Eq.~\eqref{eq:completion}, $\widehat{\boldsymbol{\theta}}_o-\boldsymbol{\mu}_o$ measures how far the fitted coefficients depart from their population mean. The cross-covariance $\Sigma_{uo}$ determines how that departure affects each remaining block. A block with zero covariance with all fitted coefficients stays at its population mean. With fixed point correspondences and Gaussian noise, observations are linear in the shape coefficients, giving closed-form solutions for the fit and conditional mean.

The $M_3$-orthogonality in Eq.~\eqref{eq:liver-direct-sum} allows the full-surface displacement energy to be summed over blocks. Restoring the previous value of $\boldsymbol{\eta}_r$ removes the displacement contributed by segment block $r$. To retain only that block's contribution after a joint liver update, we restore all other liver coefficients to their pre-update values. The retained displacement $B_{\mathrm{couinaud},r}\,\Delta\boldsymbol{\eta}_r$ is zero at every vertex outside the selected Couinaud segment.

\section{Experiments}

\subsection{Experimental setup}

All experiments use CT-derived surfaces with organ and Couinaud masks produced by automatic segmentation. The CT cohorts are drawn from AbdomenAtlas~\cite{li2024abdomenatlas} and TotalSegmentator~\cite{wasserthal2023totalsegmentator}, which supplies both the dataset and the segmentation tool; a frozen production pipeline then yields the liver host (liver and Couinaud segments) and the perihepatic model (gallbladder, portal and caval vessels, ribs, spine). Every comparison uses patient-level splits with no patient shared across training, held-out evaluation, or ablation. Accuracy is measured by surface-distance metrics (ASSD, HD95, mass-weighted RMSE) and Chamfer distance, with Couinaud consistency and update locality reported as structural metrics specific to each experiment. Each experiment below states its own cohort, baselines, and protocol; details of the production pipeline, along with reconstruction, preprocessing, hyperparameters, and hardware, are in our supplementary material.

\subsection{SA-DMR for Couinaud-consistent templates}

SA-DMR must produce, for each patient, a fixed-topology template that closely matches the liver surface while its vertices retain consistent Couinaud ownership across cases. We evaluate whether it achieves both goals together, rather than trading geometry for semantic correspondence.

We evaluate this on 1,000 strict-clean CT cases with watertight liver surfaces and Couinaud masks; 
this benchmark is drawn from the same CT pool as the CaLM-Liver cohort (899 of 1,000 cases overlap); SA-DMR registers each case independently, so the overlap does not affect the comparison.
The baselines use no Couinaud labels: affine alignment, an in-house geometry-only registration following Laplacian-based diffeomorphic shape matching (LDSM)~\cite{nakao2021statistical}, and the same method augmented with an explicit target-coverage term. SA-DMR adds staged, quality-checked Couinaud topology transfer, isolating whether region-aware supervision improves the template beyond surface fitting alone. Figure~\ref{fig:ct-to-sadmr-comparison} illustrates the pipeline and method comparison on a representative case.

\begin{table}[t]
\caption{SA-DMR benchmark on 1,000 strict-clean CT cases. Surface distances in mm, \emph{ASSD}, \emph{HD95}, and 90/95th-percentile tails \emph{HD95$_{p90}$}, \emph{TS$_{p95}$} (template-to-source); \emph{15/20} = cases above the 15/20\,mm threshold; \emph{Sem.} = exterior Couinaud consistency. $\downarrow$ lower is better except \emph{Sem.} ($\uparrow$).}
\label{tab:sadmr}
\centering
\footnotesize
\setlength{\tabcolsep}{1pt}
\begin{tabular}{@{}lrrrrrr@{}}
\toprule
Method & ASSD & HD95 & HD95$_{p90}$ & TS$_{p95}$ & Sem. & $>15/{>}20$\\
\midrule
Affine & 5.284 & 18.943 & 28.885 & 18.634 & 0.8036 & 668/324 \\
LDSM-style & 2.295 & 12.397 & 21.989 & 12.393 & 0.8131 & 241/124 \\
LDSM-style+cov. & 2.258 & 12.251 & 21.750 & 12.247 & 0.8131 & 234/122 \\
\textbf{SA-DMR} & \textbf{1.714} & \textbf{7.950} & \textbf{12.167} & \textbf{7.947} & \textbf{0.8472} & \textbf{45/16} \\
\bottomrule
\end{tabular}

\end{table}

Table~\ref{tab:sadmr} shows that Couinaud-aware supervision does not trade geometry for labels: relative to the strongest geometry-only baseline, SA-DMR jointly improves overall surface agreement, worst-case and coverage tails (T$\rightarrow$S), and exterior Couinaud consistency. The supplementary material confirms the gain is stable across cases and at scale (8,481 accepted templates; cross-source consistency), and ablations show each SA-DMR component helps.

\subsection{CaLM-Liver: Fidelity, Identifiable Control, and Local Updates}
\label{sec:exp-calm-liver}

We split the 7,491 PCA-eligible meshes (of 8,481 registered) by patient: 6,168 for training CaLM-Liver and 1,323 held out.
Following Sec.~\ref{sec:calm-liver}, the model separates segment-specific variations (56 coordinates, seven per Couinaud segment), global shape (50 coordinates), and residual details (44 coordinates) so that each group controls its own anatomy without disturbing others. To verify that our construction achieves this separation rather than merely naming arbitrary coordinates, we evaluate subspace orthogonality and regional concentration on the held-out cohort. Under the mass matrix $M_3$, the maximum cross-Gram residual between the three subspaces is $1.3\times10^{-16}$. Each segment basis $B_{\mathrm{couinaud},r}$ concentrates 100\% of its deformation energy within segment $r$ and produces zero displacement ($8.4\times10^{-17}$\,mm) outside it, whereas even the most concentrated 7D subspaces of a 150D global PCA basis spill 13.18\% of their energy outside the target segment. 

\begin{figure}[t]
\centering
\includegraphics[width=0.98\columnwidth]{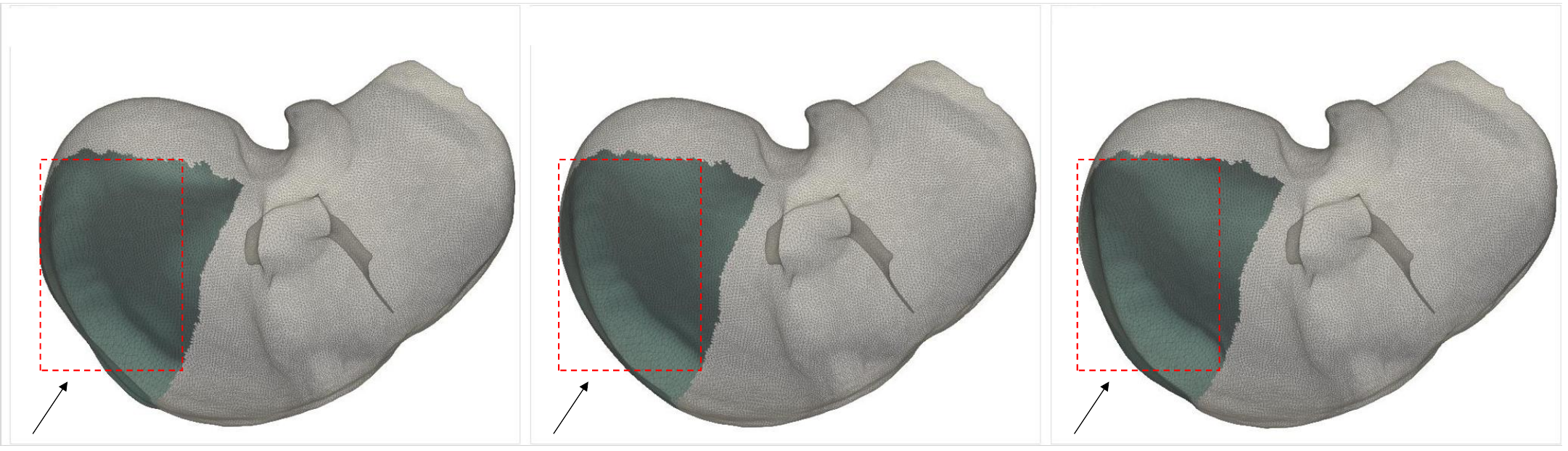}
\caption{Couinaud-local control edits. Each row sweeps one segment's three-coordinate control group from $-8\sigma$ to $+8\sigma$; the highlighted surface is that segment's owner.}
\label{fig:couinaud-control-edits}
\end{figure}

Learning the segment blocks first is also critical for regional expressiveness. Constructing a global basis first absorbs shared variation into the global modes and leaves the segment blocks with only 11.9\% of the cohort's shape variance. By learning the segment blocks first, CaLM-Liver reserves 80.1\% of the shape variance for the eight segment groups. When fitting individual target segments using only that segment's seven parameters, CaLM-Liver reduces target-segment RMSE from the template baseline of 10.31\,mm to 4.72\,mm while keeping zero displacement ($8.4\times10^{-17}$\,mm) outside the edited segment. Each seven-parameter group thus edits its own Couinaud segment \mbox{in isolation (Figure~\ref{fig:couinaud-control-edits}).}

On 1,323 held-out patients, CaLM-Liver reconstructed the complete liver surface with accuracy close to that of both 150D comparison models. Full-surface RMSE was 2.57\,mm for CaLM-Liver, down from 2.91\,mm for the 50D global PCA reference (Table~\ref{tab:direct-sum-fidelity}). At the matched 150D budget, CaLM-Liver was within 0.24\,mm of unconstrained whole-liver PCA ($B_g+B_{\mathrm{res}}$, 2.33\,mm) and within about 0.19\,mm of the model that learns the global basis before the segment bases (2.37\,mm). Median per-patient RMSE was 2.50\,mm for CaLM-Liver and 2.28\,mm for 150D whole-liver PCA, and the corresponding maximum errors were 4.28 and 4.07\,mm, compared with 5.17\,mm for the 50D reference. Whole-liver PCA modes can span segment boundaries, whereas all 56 segment modes of CaLM-Liver vanish outside their segments, and its global and residual modes carry cross-boundary deformation. Thus, at similar whole-liver reconstruction accuracy, each Couinaud segment can be edited independently through \mbox{its seven coefficients.}

\begin{table}[t]
\caption{Complete-surface reconstruction on 1,323 patient-held-out cases. Values are mass-weighted per-case RMSE in mm.}
\label{tab:direct-sum-fidelity}
\centering
{
\small
\setlength{\tabcolsep}{1pt}
\renewcommand{\arraystretch}{1.08}
\begin{tabular}{@{}>{\centering\arraybackslash}p{0.45\columnwidth}cccc@{}}
\toprule
\shortstack{Model\\decomposition} & Dim. & \shortstack{Full\\RMSE} $\downarrow$ & Median $\downarrow$ & Max $\downarrow$ \\
\midrule
\shortstack[c]{Global-PCA\\$B_g$} & 50 & 2.9106 & 2.8385 & 5.1689 \\
\shortstack[c]{Global + Residual-PCA\\$B_g+B_{\mathrm{res}}$} & 150 & 2.3324 & 2.2800 & 4.0651 \\
\addlinespace[1pt]
\shortstack[c]{CaLM-Liver\\$B_{\mathrm{couinaud}}\oplus B_g\oplus B_{\mathrm{res}\perp}$} & 150 & 2.5673 & 2.5037 & 4.2788 \\
\bottomrule
\end{tabular}
}

\end{table}

\subsection{Posterior Inference and Selective Updating}
\label{sec:exp-posterior}

\noindent\textbf{Whole-liver completion.} A segment-specific mode moves only vertices of its own segment, but the joint Gaussian prior $\mathcal{N}(\boldsymbol{\mu},\Sigma)$ retains correlations among coefficients from different blocks (Sec.~\ref{sec:prior}). We tested whether those correlations allow observations of one part of the liver to improve the estimated shape elsewhere. On 1,323 held-out patients with 10\% of surface vertices observed, RMSE in unobserved regions fell from 10.32\,mm with a diagonal prior to 5.06\,mm with full covariance. This 5.26\,mm gain measures the combined contribution of correlations within and between coefficient blocks, since the diagonal \mbox{prior removes both.}

\begin{figure}[t]
\centering
\includegraphics[width=\columnwidth]{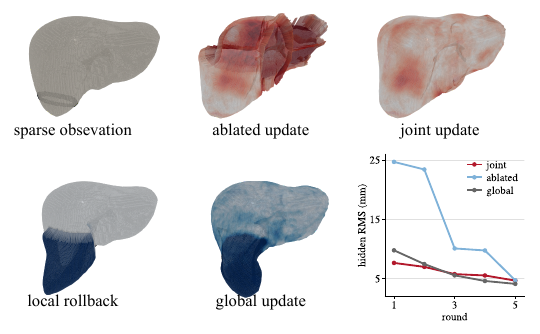}
\caption{Posterior completion and local rollback (case \texttt{BDMAP\_00004031}). \textbf{Top:} round-1 completion error to ground truth (red, 2.5--25\,mm). \textbf{Bottom:} S5-only update displacement from prior (blue, 0--6\,mm) and hidden-region RMSE \mbox{across rounds 1--5.}}
\label{fig:sparse-recovery}
\end{figure}

We isolated the contribution of cross-block covariance over five sequential rounds of simulated ultrasound-like slice observations. The first round covered only parts of S5 and S6, yet the unobserved S7 block received $21.39\,\mathrm{mm}^2$ of mean update energy through $\Sigma_{uo}$. Setting the cross-block covariances to zero removed this inferred update and raised hidden-region RMSE for the five-round protocol from 4.53 to 6.17\,mm. The two observed-region errors remained close (2.13 and 2.11\,mm). The top row of Figure~\ref{fig:sparse-recovery} shows the effect on the unseen lobe of one patient. For this patient, first-round hidden-region RMSE was 7.65\,mm with the joint prior and 24.67\,mm when cross-block covariances were removed. We also compared the full CaLM-Liver and 150D global PCA posteriors under the same slice protocol. CaLM-Liver had 0.18\,mm lower RMSE at the sparser second round, but 0.19\,mm higher RMSE at round~5 (3.27 vs.\ 3.08\,mm). Slice geometry is intrinsically harder than uniform sampling at equal vertex coverage (+0.66\,mm), and posterior covariance calibration is reported in the supplementary material.

\noindent\textbf{Selective updating.} Over the five rounds, the 56 segment coefficients carry 72.6\% of the displacement energy but yield 85.9\% of the error reduction, whereas the global and residual blocks spend 27.4\% for 14.1\% (supplementary material). We next tested whether a joint update could be restricted to S5. At each round, the displacement decomposes into contributions from the segment, global, and residual blocks. We retained the increments in the seven S5 coefficients and restored all other liver coefficients to their pre-update values. Across 1,321 cases with localized S5 deformations, this produced exactly 0.00\,mm displacement outside S5 because the retained modes vanish beyond the segment boundary. For comparison, we projected the update onto the seven-dimensional subspace of 150D global PCA most concentrated in S5. Even this subspace produced a mean displacement of 0.23\,mm outside S5 across the cohort, reaching 2.78\,mm in the example in Figure~\ref{fig:sparse-recovery} (bottom row); the top-7 PCA modes by S5 energy and random 7D subspaces leak more (supplementary material). A soft far-field penalty on the shared update lowers S5 error to 3.25\,mm yet still leaves 1.72\,mm of drift; only support restriction gives exactly zero (supplementary material).

Restricting the update to S5 also affected accuracy inside the segment. S5 RMSE was 3.97\,mm when only the CaLM-Liver S5 increment was retained and 3.49\,mm for the PCA subspace that also displaced surrounding vertices. Under whole-liver scaling, retaining only the S5 increment gave an error of 6.14\,mm, compared with 4.94\,mm for the full joint update. Rollback also bounds displacement but not self-contact: on 16 cases with large local deformations, the full update created 1,380 new contact pairs on average versus 28 with rollback (supplementary material, with a failure case). With CaLM-Liver, retaining the target segment's contribution after fitting therefore confines a local correction to that segment, while retaining the full joint update accommodates deformation \mbox{of the whole liver.}

\subsection{Role-specific perihepatic companion states}

This section tests whether sparse perihepatic observations improve the observed structure while leaving the liver and unrelated modules unchanged.

\begin{figure}[t]
\centering
\includegraphics[width=\columnwidth]{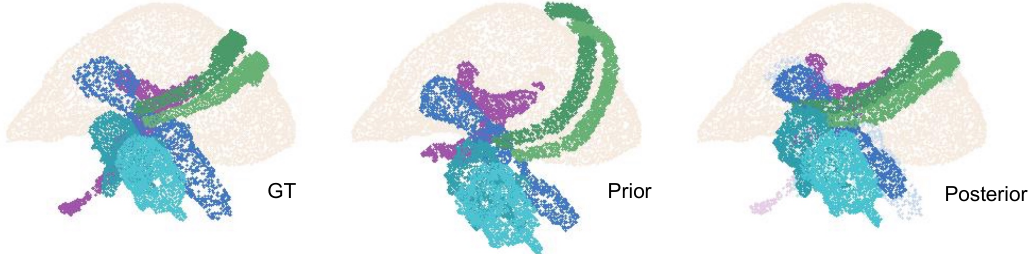}
\caption{Perihepatic context (CTX): ground truth, prior, and posterior update. Prior-only modules sit at their liver-relative mean pose; an observation updates only that module's residual, leaving the liver and other modules fixed. The example shows a \mbox{T12 vertebra module.}}
\label{fig:ctx-prior-posterior}
\end{figure}

For CTX, fitting a module’s pose to a partial surface observation produces zero liver displacement and zero drift in all non-target modules, while reducing the surface error from 11.48 to 5.76\,mm for the IVC, from 22.43 to 4.71\,mm for R9, and from 12.75 to 3.02\,mm for T12 (Figure~\ref{fig:ctx-prior-posterior}).

On 1,661 held-out cases, we evaluated how gallbladder reconstruction accuracy varied with the number of observed surface points (Table~\ref{tab:gb-companion-state}). Liver observations alone provided a coarse estimate of the gallbladder. The CaLM-GB prior gave a Chamfer distance of 12.38\,mm, only 0.53\,mm lower than the 12.91\,mm obtained with the mean-pose prior; this host limit decomposes into shape (4.5\,mm), root orientation (3.9), convention (3.7), and attachment point (2.8; supplementary material). We then fitted the gallbladder's attachment and intrinsic shape to the observed gallbladder points. The distance fell to 7.05\,mm with eight points, 5.00\,mm with 32 points, and 3.07\,mm with 128 points. The full surface gave 1.84\,mm, with the liver fixed in every fit.

\begin{table}[t]
\caption{GB companion-state evidence (1,661 held-out cases). $K$ = number of observed GB surface points; GB observations sharpen the companion state while the liver stays fixed \mbox{(non-target drift $=0$).}}
\label{tab:gb-companion-state}
\centering
\footnotesize
\setlength{\tabcolsep}{4pt}
\begin{tabular}{@{}p{0.42\columnwidth}@{\quad}p{0.42\columnwidth}@{}}
\toprule
\multicolumn{2}{c}{GB Chamfer distance $\downarrow$ (mm)} \\
\midrule
Mean pose \hfill 12.91 & Liver-only \hfill 12.38 \\
Sparse, $K{=}8$ \hfill 7.05 & Sparse, $K{=}32$ \hfill 5.00 \\
Sparse, $K{=}128$ \hfill 3.07 & Full surface \hfill 1.84 \\
\bottomrule
\end{tabular}

\end{table}

We measured liver displacement after fitting a BOSS-like liver--gallbladder statistical shape model to gallbladder vertices in 190 paired cases. The fit gave a mean gallbladder RMSE of 4.32\,mm and induced a mean RMS liver displacement of 14.01\,mm (95th percentile, 22.67\,mm). In this model the same latent coefficients generate both surfaces, so adjusting them to fit gallbladder observations also changes the liver. CaLM-GB fits the gallbladder attachment and shape using coefficients specific to the gallbladder.

Finally, we tested the reverse dependence by deforming the liver itself. Under a 12\,mm non-rigid liver deformation, attachment drift was 2.93\,mm with the surface attachment and 13.86\,mm when placement was fixed in world coordinates. Independent sweeps of the placement and shape parameters yielded 0.0\,mm of cross-talk at the attachment origin, $0.0^\circ$ at the root axis, and an intrinsic-shape residual below $10^{-6}$\,mm (supplementary material). The surface attachment thus follows the host when the liver deforms. When a vessel, bone, or gallbladder is itself observed, CaLM can refine the target pose or shape while leaving the liver and other modules fixed.

\section{Conclusion}

We presented CaLM, a liver-centered parametric model built on an
SA-DMR fixed-topology Couinaud host. It separates segment-specific,
global, and residual liver variation from perihepatic context pose and
gallbladder state, preserving reconstruction accuracy while enabling
independent regional control. With a joint population prior, sparse
observations complete unobserved anatomy through cross-block
covariances, and updates stay traceable by source and reversible
without far-field drift. Owing to its controllability,
CaLM can underpin clinical and robotic organ estimation.

\clearpage
\section*{LLM Usage Statement}

The authors take full responsibility for all submitted content, regardless of any use of LLMs or AI tools. Below, we report the highest level of LLM or AI-tool involvement at each stage of this work, using two levels: \emph{Assist} (editing or refining author-produced content) and \emph{Generate} (the authors reviewed, edited, or approved tool-generated work obtained through one-shot or interactive use).

\begin{itemize}
\item Writing and editing text (language, restructuring, drafting prose): Generate.
\item Related work and citations: Assist.
\item Code and implementation: Generate.
\item Experiments (design, execution, and analysis of results): Generate.
\item Figures, diagrams, and visual material: Generate.
\item Data (synthetic data, dataset creation, annotation): no LLM use; organ and Couinaud masks come from existing automatic segmentation tools (Sec.~4.1).
\item Research ideas, hypotheses, claims, or conclusions: Assist.
\end{itemize}

In addition, we provided the full manuscript, or major parts of it, to models from OpenAI (ChatGPT/GPT) and Anthropic (Claude) to obtain reviewer-style feedback.

\nocite{lorensen1987marching}
{
    \small
    \bibliographystyle{ieeenat_fullname}
    \bibliography{main}
}

\input{suppl}

\end{document}

%% file: suppl.tex
\setcounter{figure}{0}
\setcounter{table}{0}
\renewcommand{\thetable}{S\arabic{table}}
\renewcommand{\thefigure}{S\arabic{figure}}
\setlength{\tabcolsep}{4pt}
\renewcommand{\arraystretch}{1.10}
\setcounter{secnumdepth}{0}
\clearpage
\setcounter{page}{1}
\maketitlesupplementary

\label{supplementary-material}

\subsection*{A. Data and CT-to-Mesh
Preprocessing}\label{a.-data-and-ct-to-mesh-preprocessing}

The pipeline starts from CT volumes, not meshes. The same preprocessing
rules are applied to both source cohorts. Only cases that pass the
required data and mesh checks enter SA-DMR and the later CaLM
experiments.

\subsubsection*{A.1 Original CT data and how it was
obtained}\label{a.1-original-ct-data-and-how-it-was-obtained}

We use CT scans from two public datasets. TotalSegmentator~\cite{wasserthal2023totalsegmentator} contains CT scans from many parts of the body and covers
many anatomical structures. We use 717 cases from this dataset.
AbdomenAtlas~\cite{li2024abdomenatlas} is a large, multi-center collection of
abdominal CT scans. We use 9,136 cases from this dataset.

Together, these 9,853 CT scans are the input to our pipeline. These
numbers are the cases used in this study, not the full size of either
public dataset. We do not use a private clinical dataset. Both datasets
were downloaded before segmentation and mesh reconstruction. The 717
TotalSegmentator cases were downloaded in batches from the
TotalSegmentator collection on Hugging Face
\url{https://huggingface.co/datasets/mrmrx/CADS-dataset/tree/main/0037_totalsegmentator}.
The 9,136 AbdomenAtlas cases were downloaded from the AbdomenAtlas
public release
\url{https://github.com/MrGiovanni/AbdomenAtlas} and unpacked before
segmentation and mesh reconstruction.

\subsubsection*{A.2 Automatic segmentation before mesh
reconstruction}\label{a.2-automatic-segmentation-before-mesh-reconstruction}

We used TotalSegmentator version 2.13.0 to identify the anatomical
structures in each CT scan. The output for each structure is a
three-dimensional mask that shows where that structure is located. We ran four main segmentation steps because a single TotalSegmentator run does
not produce everything needed by our pipeline. First, we used its faster
whole-body setting to obtain the liver, gallbladder, major abdominal
vessels, nearby organs, ribs, and vertebrae. Second, we used the normal,
higher-detail setting to divide the liver into Couinaud segments 1--8.
Third, we used the same higher-detail setting to segment the liver
vessels. Finally, we used this setting to obtain the body outline and skin. Table~\ref{tab:s05} also lists an optional fifth step that repeats the gallbladder with the higher-detail setting.

\begin{table}[!htbp]
\centering
\small
\begin{tabular}{@{}
  >{\raggedright\arraybackslash}m{(\linewidth - 2\tabcolsep) * \real{0.42000}}
  >{\raggedright\arraybackslash}m{(\linewidth - 2\tabcolsep) * \real{0.58000}}@{}}
\toprule
\sitabletexthead{Segmentation step} &
\sitabletexthead{Parameters} \\
\midrule
Whole-body structures & \texttt{task=total}, \texttt{fast=True} \\
\addlinespace[3.5pt]
Couinaud segments & \texttt{task=liver\_segments}, \texttt{fast=False} \\
\addlinespace[3.5pt]
Liver vessels & \texttt{task=liver\_vessels}, \texttt{fast=False} \\
\addlinespace[3.5pt]
Body outline & \texttt{task=body}, \texttt{fast=False} \\
\addlinespace[3.5pt]
Gallbladder repeat & \texttt{task=total}, \texttt{roi\_subset=}\newline \texttt{["gallbladder"]}, \texttt{fast=False} \\
\bottomrule
\end{tabular}
\caption{TotalSegmentator settings used before mesh reconstruction.}\label{tab:s05}
\end{table}

We used the same settings for both datasets. We did not change
the internal model parameters of TotalSegmentator. After segmentation,
we checked the masks before converting them into meshes, as described in
Section~A.3.

\subsubsection*{A.3 Checking CT and mask
alignment}\label{a.3-checking-ct-and-mask-alignment}

Every anatomical mask must match its CT scan in both image size and
spatial coordinates. We checked these two conditions before mesh
reconstruction. A difference larger than \(10^{-6}\) in the
voxel-to-world transformation was treated as a mismatch, and a
mismatched mask was not used for mesh reconstruction.

\subsubsection*{A.4 Converting masks into surface
meshes}\label{a.4-converting-masks-into-surface-meshes}

After the alignment check, we converted each accepted mask into a
triangular surface mesh in physical CT coordinates. Each anatomical
structure was reconstructed separately by the same four-step procedure.

\begin{enumerate}
\item \textbf{Clean the mask.} A missing, unreadable, or very small mask
  (fewer than 50 voxels) was not reconstructed. We removed small
  disconnected fragments and filled enclosed holes. For most structures
  we kept the largest connected region; for the portal and splenic veins
  we kept every branch with at least 50 voxels.
\item \textbf{Extract a surface in physical CT coordinates.} We built a
  signed distance field in physical units, smoothed it to reduce voxel
  stair steps, and used marching cubes~\cite{lorensen1987marching} at the
  zero level set. The vertices were then moved into CT world
  coordinates.
\item \textbf{Condition the triangular surface.} We removed duplicate or
  invalid faces, applied Taubin smoothing, remeshed toward the target
  edge length, closed only small surface holes, simplified excess faces,
  and made all normals point outward.
\item \textbf{Record mesh quality.} For every final surface we recorded
  the triangle count, connected components, watertightness, volume
  agreement, and distance to the mask boundary. These measurements drive
  the strict-clean cohort rules in Section~A.5.
\end{enumerate}

This procedure was applied to the liver, Couinaud segments 1--8,
gallbladder, portal and splenic veins, inferior vena cava, selected ribs
and vertebrae, and skin. The structure-specific reconstruction settings are reported in
Section~A.6. Figure~\ref{fig:s07} shows four real stages of one accepted
liver, from the cleaned mask boundary to the final simplified mesh.

\setcounter{figure}{0}
\begin{figure*}[!t]
\centering
\makebox[\textwidth][c]{\includegraphics[width=1.10\textwidth,height=0.52\textheight,keepaspectratio]{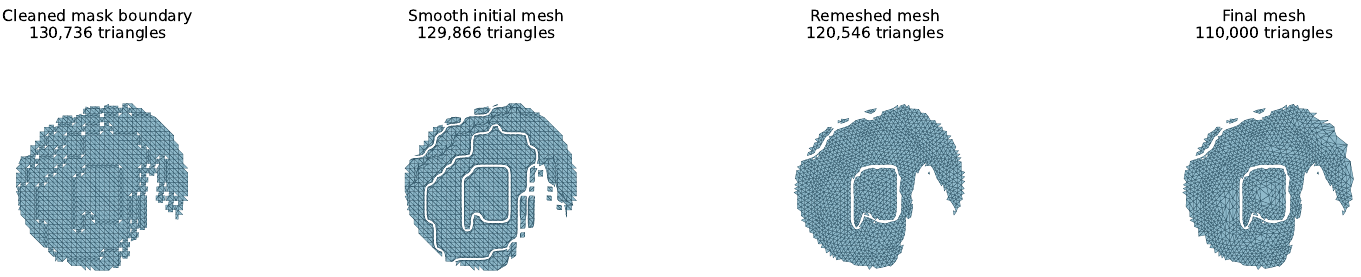}}
\caption{Four real stages of liver mesh reconstruction.}\label{fig:s07}
\vspace{1.2\baselineskip}
\end{figure*}

\subsubsection*{A.5 Strict-clean cohort and final liver
quality}\label{a.5-strict-clean-cohort-and-final-liver-quality}

We applied the same clean-cohort rules to both datasets after mesh
reconstruction. A case entered the strict-clean cohort only when every
requirement in Table~\ref{tab:s07} was met. The checks were applied in a
fixed order; a failed liver reconstruction, a missing Couinaud segment
mesh, or a failed geometry check led to exclusion. Only cases with none
of these problems were labeled strict clean and used as the main SA-DMR
cohort.

\begin{table}[!htbp]
\centering
\small
\begin{tabular}{@{}
  >{\raggedright\arraybackslash}m{(\linewidth - 2\tabcolsep) * \real{0.44000}}
  >{\raggedright\arraybackslash}m{(\linewidth - 2\tabcolsep) * \real{0.56000}}@{}}
\toprule
\sitabletexthead{Check} &
\sitabletexthead{Requirement for the\\strict clean cohort} \\
\midrule
Liver reconstruction & Completed successfully \\
\addlinespace[3.5pt]
Closed surface & The liver mesh had no holes or open boundaries \mbox{(watertight)} \\
\addlinespace[3.5pt]
Volume agreement & The mesh volume differed from the liver-mask volume by no more than 1.5\% \\
\addlinespace[3.5pt]
Connected surface & The liver mesh formed exactly one connected piece \\
\addlinespace[3.5pt]
Mesh size & The liver mesh had at least 1,000 faces \\
\addlinespace[3.5pt]
Surface agreement & Mean surface-to-mask distance \(\leq 1.5\) mm and its 95th percentile \(\leq 3.0\) mm \\
\addlinespace[3.5pt]
Scan coverage & The liver mask did not touch the CT image boundary \\
\addlinespace[3.5pt]
Liver segments & Meshes for all eight Couinaud segments were available \\
\addlinespace[3.5pt]
Anatomical context & A record of the locations of key anatomical reference structures, together with the gallbladder mesh and portal/splenic vein mesh, was available \\
\bottomrule
\end{tabular}
\caption{Requirements for inclusion in the strict clean cohort.}\label{tab:s07}
\end{table}

Of the 9,853 input
cases, 8,481 passed every required check: 453 of 717 TotalSegmentator
cases and 8,028 of 9,136 AbdomenAtlas cases. The remaining cases were
kept only for extra tests, sent for visual review, or excluded; the most
common reasons were poor agreement between the liver mask and mesh and a
non-watertight liver surface.

We then checked the final liver mesh of every case in the clean cohort.

All 8,481 final liver meshes were one closed, connected surface. Their
median volume difference was 0.22\% in both datasets, and the largest
volume difference was 1.08\% for TotalSegmentator and 1.43\% for
AbdomenAtlas, both below the pre-specified 1.5\% limit. Each final liver
mesh had 110,000 triangles.

\subsubsection*{A.6 Final reconstruction settings, hyperparameter search,
and reproducibility}\label{a.6-final-reconstruction-settings-hyperparameter-search-and-reproducibility}

The final structure-specific reconstruction settings were selected on
fixed development cases and then frozen. Table~\ref{tab:s11} reports the
settings used in the final runs, and they were applied unchanged to both
public CT cohorts.

\begin{table*}[!t]
\centering
\small
\begin{tabular}{@{}
  >{\raggedright\arraybackslash}m{(\linewidth - 6\tabcolsep) * \real{0.27000}}
  >{\raggedright\arraybackslash}m{(\linewidth - 6\tabcolsep) * \real{0.43000}}
  >{\centering\arraybackslash}m{(\linewidth - 6\tabcolsep) * \real{0.15000}}
  >{\centering\arraybackslash}m{(\linewidth - 6\tabcolsep) * \real{0.15000}}@{}}
\toprule
\sitabletexthead{Structure} &
\sitabletexthead{Smoothing \mbox{(voxels; \(\lambda/\mu\)/rounds)}} &
\sitablehead{Edge \mbox{(mm)}} &
\sitablehead{Faces} \\
\midrule
Liver & 0.713; 0.440 / -0.405 / 35 & 1.335 & 110k \\
Couinaud segments 1--8 & 0.386; 0.376 / -0.431 / 29 & 1.285 & 8k \\
Gallbladder & 0.479; 0.530 / -0.641 / 17 & 1.675 & 5.5k \\
Portal and splenic veins & 0.500; 0.500 / -0.530 / 5 & 1.500 & 4k \\
Inferior vena cava & 0.600; 0.500 / -0.530 / 6 & 1.800 & 3k \\
Vertebrae and ribs & 0.445; 0.509 / -0.542 / 64 & 2.849 & 6.5k \\
Skin & 1.500; 0.500 / -0.530 / 10 & 5.000 & 8k \\
\bottomrule
\end{tabular}
\caption{Final structure-specific surface-generation settings.}\label{tab:s11}
\end{table*}

These settings were chosen with Optuna, which uses the results of
earlier tests to propose the next combination of settings. Here, a
\emph{trial} means one tested combination of reconstruction settings; it
is not an SA-DMR experimental round. We searched four parameter groups
separately: liver, Couinaud segments 1--8, vertebrae and ribs, and
gallbladder. Liver and Couinaud-segment trials used 75 fixed cases each,
because these surfaces are the main inputs to SA-DMR; vertebra/rib and
gallbladder trials used 30 fixed cases. Each candidate was run once, and
the reconstruction is deterministic for a fixed setting and input mask.
The case list was fixed before each search, and we did not set a random
seed for Optuna, so a new search may test settings in a different order.
The reported search ranges, fixed case lists, scoring rule, and final
settings together specify how the configuration was chosen.

\begin{table*}[!t]
\centering
\small
\begin{tabular}{@{}
  >{\raggedright\arraybackslash}m{(\linewidth - 6\tabcolsep) * \real{0.25000}}
  >{\raggedright\arraybackslash}m{(\linewidth - 6\tabcolsep) * \real{0.25000}}
  >{\raggedright\arraybackslash}m{(\linewidth - 6\tabcolsep) * \real{0.25000}}
  >{\raggedright\arraybackslash}m{(\linewidth - 6\tabcolsep) * \real{0.25000}}@{}}
\toprule
\sitabletexthead{Parameter} &
\sitabletexthead{Liver surface} &
\sitabletexthead{Couinaud segments} &
\sitabletexthead{Other structures} \\
\midrule
SDF smoothing & 0.15--0.75 & 0.12--0.70 & 0.35--1.25 \\
Taubin \(\lambda\) & 0.25--0.55 & 0.25--0.55 & 0.35--0.65 \\
Taubin \(\mu\) & -0.65 to -0.30 & -0.65 to -0.30 & -0.65 to -0.35 \\
Smoothing steps & 0--35 & 0--30 & 5--100 \\
Target edge length & 0.45--1.60 mm & 0.35--1.30 mm & 1.00--4.00 mm \\
Target faces & 30,000--200,000, step 5,000 & 8,000--80,000, step 2,000 & 2,500--9,000, step 500 \\
Decimation quality & 0.55--0.95 & 0.55--0.95 & 0.30--0.80 \\
Maximum hole size & 80--500 & 40--350 & 10--80 \\
\bottomrule
\end{tabular}
\caption{Hyperparameter ranges considered for mesh reconstruction.}\label{tab:s16}
\end{table*}

We selected the trial with the lowest overall quality score. The score
gave the largest penalties to failed reconstructions, invalid surfaces,
and missing masks, and then penalized holes, poor volume agreement, a
missing volume measurement, a large distance from the mask boundary,
uneven surface normals, and a rough surface. For the liver and Couinaud
segments, the score gave extra weight to a valid closed surface, volume
agreement, and close agreement with the mask boundary, and did not
penalize their triangle count because they are the main surfaces used
for registration. For the other structures, the score also discouraged
meshes with more triangles than needed. The follow-up search for the
portal/splenic veins and inferior vena cava did not finish, so these
structures and the skin kept the validated settings reported in
Table~\ref{tab:s11}.

We do not release a public case-ID manifest; Section~F.6 describes how reproduction is assessed.

\subsection*{B. SA-DMR Template Construction and
Validation}\label{b.-sa-dmr-template-construction-and-validation}

\subsubsection*{B.1 Final input-output contract and canonical
template}\label{b.1-final-input-output-contract-and-canonical-template}

The CT-to-mesh procedure and its quality checks are described in Section
A. SA-DMR starts from an accepted liver surface \(Y_i\) and its eight
Couinaud masks \(M_i\), and transfers one labelled template
\(T=(\bar V_0,F,\ell)\) to it: \(\bar V_0\) is the template vertex
positions, \(F\) the fixed triangle list, and \(\ell\) the per-vertex
Couinaud label. The output \(V_i^\star\) keeps the same vertex order and
faces \(F\) for every case---only the positions change---so vertex \(j\)
and its Couinaud label name the same anatomical spot across the cohort.

We used a population-mean template built on the topology of case s0473:
193 registered livers were averaged after being brought into that
topology, and it keeps s0473's vertex order and faces so the averaged
shape stays a valid, closed mesh with fixed correspondence. A population
mean is a more neutral starting shape than any one patient's liver---it
lies near the middle of the cohort instead of carrying one individual's
particular anatomy, so each new case needs only a small, even
deformation to reach it. We selected it from three candidate mean
templates on a fixed 193-case validation set: the best balance of
surface fit and exterior Couinaud agreement, with the lowest mean
surface distance (2.975 mm) and the highest semantic agreement (0.8623),
while all candidates passed the mesh-safety checks.

\begin{table*}[!t]
\centering
\small
\setlength{\tabcolsep}{3pt}
\begin{tabular}{@{}
  >{\raggedright\arraybackslash}m{(\linewidth - 8\tabcolsep) * \real{0.15790}}
  >{\centering\arraybackslash}m{(\linewidth - 8\tabcolsep) * \real{0.21050}}
  >{\centering\arraybackslash}m{(\linewidth - 8\tabcolsep) * \real{0.21050}}
  >{\centering\arraybackslash}m{(\linewidth - 8\tabcolsep) * \real{0.21050}}
  >{\centering\arraybackslash}m{(\linewidth - 8\tabcolsep) * \real{0.21060}}@{}}
\toprule
\sitabletexthead{Mean-template\\topology} &
\sitablehead{Mean surface distance \mbox{(mm)}} &
\sitablehead{HD95 \mbox{(mm)}} &
\sitablehead{Exterior semantic agreement} &
\sitablehead{Cases passing mesh checks} \\
\midrule
s0473 & \textbf{2.9750} & 7.8913 & \textbf{0.8623} & 193/193 \\
s0551 & 3.0182 & \textbf{7.8767} & 0.8196 & 193/193 \\
s1339 & 3.0443 & 8.2905 & 0.8513 & 193/193 \\
\bottomrule
\end{tabular}
\caption{Candidate mean templates evaluated on the fixed validation set.}\label{tab:s19}
\end{table*}

Table \ref{tab:s19} compares the fixed candidate templates, and Figure
\ref{fig:s08} shows the two selected CT-to-CaLM examples. The labels
\(\ell\) are fixed before registration. A template vertex is treated as
a regional-boundary vertex when one of its incident faces contains a
different label. These fixed labels and boundary vertices are used only
to guide the deformation; they are not copied from the target as a hard
surface label map.

\setcounter{figure}{1}
\begin{figure*}[!t]
\centering
\includegraphics[width=\textwidth,height=0.52\textheight,keepaspectratio]{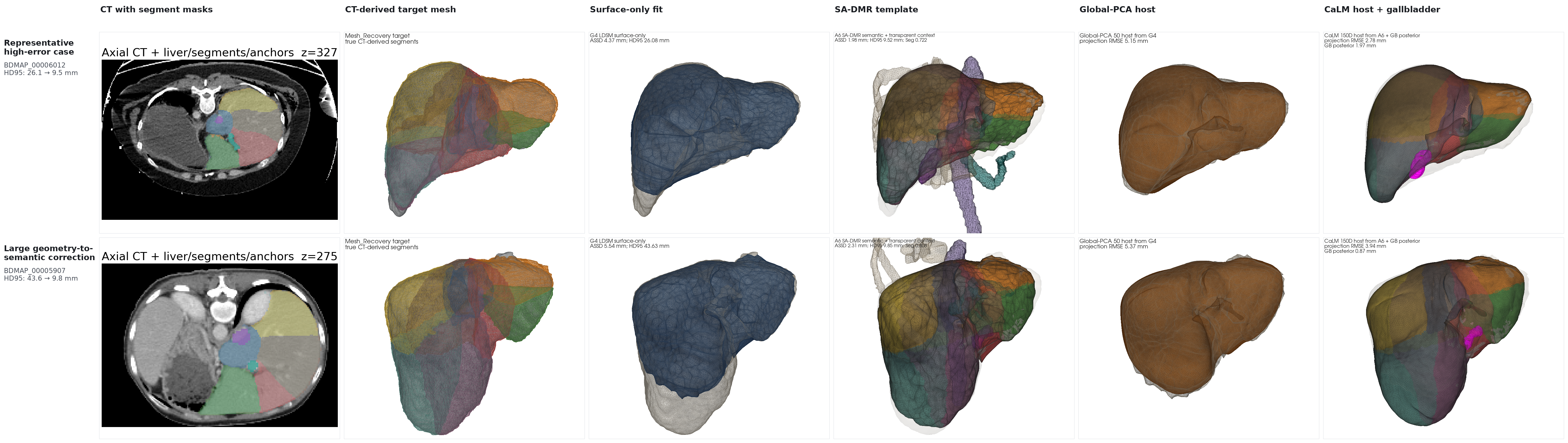}
\caption{Two real examples from CT to the final CaLM representation. Each row follows the same sequence: CT with the automatic segment masks, CT-derived target mesh, surface-only fit, SA-DMR fixed-topology template, Global-PCA host, and CaLM host with the gallbladder estimate. The first row is a representative case with a large initial surface error. The second row was selected because the semantic stage makes a large correction to the surface-only result. These panels illustrate the pipeline and its behavior in individual cases; the cohort-level comparison is reported in Section B.6.}\label{fig:s08}
\end{figure*}

\subsubsection*{B.2 Why the raw segment-surface loss
fails}\label{b.2-validation-of-raw-couinaud-segment-surface-supervision}

An early version of the method made one mesh for each Couinaud mask and pulled template vertices toward the nearest point on the mesh with the same segment label. This does not work as exterior supervision. A Couinaud mask is a three-dimensional region inside the liver, so its surface includes artificial cut planes where it meets another segment. These points are not on the outer liver boundary. We checked this in 28 livers by measuring how far sampled segment-surface points lie from the whole-liver exterior. The case-wise 95th-percentile distance averaged 18.9~mm for S1--S4 and 27.8~mm for S5--S8, and 27.3\% of all sampled points were more than 10~mm inside the liver. The problem comes from how a volumetric mask becomes a surface, not from the nearest-neighbour search.

We then ran a validation experiment on 150 cases. Starting from the same
geometric fit and keeping smoothing fixed, we changed only the strength
of a direct pull toward the raw segment surfaces, and measured
inward-field exterior semantic consistency and mesh safety; a mesh was
considered unsafe when its face-flip rate exceeded 0.001.

\begin{table*}[!t]
\centering
\small
\setlength{\tabcolsep}{3pt}
\begin{tabular}{@{}
  >{\raggedright\arraybackslash}m{(\linewidth - 8\tabcolsep) * \real{0.15790}}
  >{\centering\arraybackslash}m{(\linewidth - 8\tabcolsep) * \real{0.21050}}
  >{\centering\arraybackslash}m{(\linewidth - 8\tabcolsep) * \real{0.21050}}
  >{\centering\arraybackslash}m{(\linewidth - 8\tabcolsep) * \real{0.21050}}
  >{\centering\arraybackslash}m{(\linewidth - 8\tabcolsep) * \real{0.21060}}@{}}
\toprule
\sitabletexthead{Pull strength} &
\sitablehead{Semantic consistency} &
\sitablehead{Safe outputs} &
\sitablehead{Failed cases} &
\sitablehead{Max face-flip rate} \\
\midrule
0.005 & 0.7862 & 93.3\% & 0/150 & 0.00032 \\
0.030 & 0.8069 & 78.7\% & 22/150 & 0.00610 \\
0.060 & 0.8287 & 24.0\% & 104/150 & 0.01032 \\
\bottomrule
\end{tabular}
\caption{Safety test for direct attraction to raw segment surfaces.}\label{tab:s21}
\end{table*}

Table \ref{tab:s21} shows the trade-off. Raising the pull strength from 0.005 to 0.060 lifts exterior semantic consistency from 0.7862 to 0.8287, but the share of mesh-safe outputs falls from 93.3\% to 24.0\% and deformation failures rise from 0/150 to 104/150. Here consistency is agreement with the automatically derived exterior semantic field, not with manual labels. Stronger pulls raise it only by making many meshes unsafe, so the final method does not use complete segment surfaces as correspondence targets. SA-DMR instead builds targets on the whole-liver exterior and applies bounded updates with quality control.

\subsubsection*{B.3 Exterior Couinaud semantic
field}\label{b.3-exterior-couinaud-semantic-field}

The final method turns the eight three-dimensional Couinaud masks into
labels that can be used on the \emph{outer liver surface}. It does this
locally at every target-mesh vertex: look a short distance under the
liver surface, ask which Couinaud mask is present there, and keep the
answer only when the evidence is clear. All distances below are in millimetres. For case \(i\), \(Y_i=(X_i,F_i)\) is the target liver mesh, \(x_j\) is its vertex \(j\), and \(M_r\) is the binary CT mask of Couinaud segment \(r\). The indices \(r,s,k\) run over \(\{1,\ldots,8\}\), and \(A\) is the CT voxel-to-world affine.

\paragraph{B.3.1 Step 1: define an outward normal}

For each triangle \(f=(a,b,c)\) touching vertex \(j\), we form a face
normal from two edges, add the normals of all triangles containing \(j\),
and normalize:
\[
\begin{aligned}
\tilde n_j &= \sum_{f\ni j}(x_b-x_a)\times(x_c-x_a),\\
n_j &= \frac{\tilde n_j}{\lVert\tilde n_j\rVert_2}.
\end{aligned}
\]
We then compare \(n_j\) with the vector from the liver centre \(\bar x\)
to \(x_j\). If \(n_j^\top(x_j-\bar x)<0\), the normal faces inward and we
reverse it. Thus \(n_j\) always points out of the liver, and \(-n_j\)
into it.

\paragraph{B.3.2 Step 2: probe the CT volume inward}

For each vertex \(x_j\), we make a 10-mm line into the liver:
\[
z_{jq}=x_j-d_qn_j,
\qquad
d_q\in\{0.5,1.0,\ldots,10.0\}\ \mathrm{mm}.
\]
Since \(n_j\) points outward, subtracting \(d_qn_j\) moves \(d_q\) mm
inward. To read a mask we convert to CT voxel coordinates,
\[
u_{jq}=\left[A^{-1}\begin{pmatrix}z_{jq}\\1\end{pmatrix}\right]_{1:3},
\]
and read the nearest voxel of every binary mask (samples outside the CT
image are treated as zero). A segment hit is
\[
m_{rjq}=\mathbf{1}\!\left[\operatorname{NN}(M_r,u_{jq})>0.5\right],
\]
so \(m_{rjq}=1\) means the inward probe at vertex \(j\), depth \(d_q\),
lies in segment \(r\).

\paragraph{B.3.3 Step 3: combine the 20 observations into one label}

We give depth \(d_q\) the weight
\[
w_q=\frac{1}{\max(d_q,1.0)},
\]
which favours information close to the exterior without discarding deeper
information (depths 0.5 and 1.0 mm both have weight 1; 10.0 mm has weight
0.1). The weighted evidence for segment \(r\) at vertex \(j\) is
\[
s_{rj}=\sum_{q=1}^{20}w_qm_{rjq},
\]
and the normalized probabilities are
\[
p_{rj}=
\begin{cases}
\dfrac{s_{rj}}{\sum_{k=1}^{8}s_{kj}},&\sum_{k=1}^{8}s_{kj}>0,\\[6pt]
0,&\text{otherwise.}
\end{cases}
\]
If the denominator is zero, no segment mask was found along the probe
line and the vertex is unsupported. Otherwise the provisional label is
\(\hat r_j=\arg\max_r p_{rj}\), and confidence is the gap between the
largest and second-largest probabilities:
\[
c_j=p_{(1),j}-p_{(2),j}.
\]
A value near 1 means one segment clearly wins; near 0 means two segments
have similar support, as expected near a regional boundary.

\paragraph{B.3.4 Step 4: build core and boundary targets}

The target core set for segment \(r\) uses the minimum confidence
\(\tau_{\mathrm{core}}\):
\[
C_r=\left\{x_j:\hat r_j=r,\ c_j\ge\tau_{\mathrm{core}}\right\}.
\]
Points in \(C_r\) are not near a label transition and are safe interior
targets. In the first semantic pass \(\tau_{\mathrm{core}}=0.45\); in the
selective pass it is 0.52. For a segment pair \(r<s\), where
\(\operatorname{Top2}(p_j)\) denotes the two segments with the largest
probabilities, a probability-defined boundary target is
\[
B^{\mathrm{prob}}_{rs}=\left\{x_j:
\begin{aligned}
& \operatorname{Top2}(p_j)=\{r,s\},\\
& |p_{rj}-p_{sj}|\le\tau_{\mathrm{bal}},\\
& p_{rj}+p_{sj}\ge\tau_{\mathrm{sup}}
\end{aligned}\right\}.
\]
The three conditions require \(r\) and \(s\) to be the two leading
labels, close enough to represent a transition, and jointly supported
enough to rule out background. The first pass uses
\(\tau_{\mathrm{bal}}=0.20\), \(\tau_{\mathrm{sup}}=0.48\); the selective
pass uses 0.14 and 0.54,
so the second pass uses fewer, clearer boundary points. When normal sampling yields too few points for a valid pair, we
add adjacent labelled target vertices (confidence at least 0.05) as
\(B^{\mathrm{adj}}_{rs}\), so the final target boundary is
\[
B_{rs}=B^{\mathrm{prob}}_{rs}\cup B^{\mathrm{adj}}_{rs}.
\]

\paragraph{B.3.5 Step 5: apply the same pair rule on the template}

The template label \(\ell_j\) never changes. With \(\mathcal N_T(j)\) the
mesh neighbours of template vertex \(j\), the template boundary for pair
\((r,s)\) is
\[
D_{rs}=\left\{j:
\begin{aligned}
& \ell_j\in\{r,s\},\\
& \exists k\in\mathcal N_T(j)\ \text{with}\ \{\ell_j,\ell_k\}=\{r,s\}
\end{aligned}\right\}.
\]
During semantic fitting, a non-boundary template vertex with label \(r\)
matches only \(C_r\), and a vertex in \(D_{rs}\) matches only \(B_{rs}\);
its move toward the nearest allowed target is clipped to the
stage-specific limit. If the allowed set is empty, the vertex receives no
semantic data term and is moved only by the geometric and smoothness
terms.

This is not a ray cast toward an arbitrary organ. It is a short, local
measurement from the liver surface inward in the CT volume, and it
removes the internal-cut-plane problem of Section B.2: every accepted
semantic target is anchored to a point on the whole-liver exterior before
its segment evidence is read. A \emph{core} point has a clear label and is
used only by template vertices of that same label; a \emph{boundary}
point is assigned to a segment pair when those two segments are the two
most likely labels, similarly probable, and jointly supported. Template
boundary vertices are fixed in advance---vertices on faces where the
template labels change---and a boundary vertex for segments \(r\) and
\(s\) matches only the target boundary for that same pair.

\paragraph{B.3.6 Coverage and consistency of inward sampling}

Before final registration, we measured the coverage of the inward field
and its agreement with the fixed template labels after registration on 54
independent template-to-target registrations. This is a consistency check
in the registration setting, not a comparison with manually drawn
exterior Couinaud labels, which are unavailable (Table \ref{tab:s25}).

\begin{table}[!htbp]
\centering
\small
\begin{tabular}{@{}
  >{\raggedright\arraybackslash}m{(\linewidth - 4\tabcolsep) * \real{0.35000}}
  >{\centering\arraybackslash}m{(\linewidth - 4\tabcolsep) * \real{0.36000}}
  >{\centering\arraybackslash}m{(\linewidth - 4\tabcolsep) * \real{0.29000}}@{}}
\toprule
\sitabletexthead{Points included\\in the check} &
\sitablehead{Median agreement with template label} &
\sitablehead{Retained exterior points} \\
\midrule
All supported inward-sampled points & 0.8278 & 95.5\% mask-labelled target coverage \\
High-confidence points, \(c(x)\geq0.20\) & 0.8398 & 89.6\% \\
High-confidence points, \(c(x)\geq0.35\) & 0.8414 & 89.0\% \\
\bottomrule
\end{tabular}
\caption{Coverage and consistency of inward-sampled exterior semantic labels.}\label{tab:s25}
\end{table}

Across the target surface, 95.5\% of points received an inward-sampled
mask label; the confidence rule then withheld labels from a further 5.9
percentage points, raising agreement by 1.2--1.4 points while retaining
almost 90\% of the exterior. The field is dense enough to guide
registration without forcing a label at every surface location. The
template-side mask-label coverage was 96.7\%. Together with the
structural audit in Section B.2, these results support the inward field
as a usable and safer source of exterior semantics than full segment
surfaces. In both the first and adaptive passes, an unsupported,
uncertain, or mismatched point receives no semantic update---the key
difference from using the complete surfaces of the original masks.

\subsubsection*{B.4 QC-gated staged
optimization}\label{b.4-qc-gated-staged-optimization}

The final SA-DMR chain is
\[
\begin{gathered}
V_i^{\mathrm{coarse}} \rightarrow V_i^{\mathrm{geo}} \rightarrow V_i^{\mathrm{sem}}\\
\rightarrow V_i^{\mathrm{polish}} \rightarrow V_i^\star .
\end{gathered}
\]
The superscript names the stage of the same template mesh, and \(V_i^\star\) is the final accepted mesh. The face list \(F\) and the vertex order never change.

Each arrow is a proposed mesh update, not an automatic overwrite. The
quality check after every update either accepts the new mesh or keeps the
last accepted mesh, which prevents a late semantic or polish step from
undoing a good geometric fit.

\subsubsection*{B.5 Final settings and reproducibility
details}\label{b.5-final-settings-and-reproducibility-details}

All settings below were frozen before the 1,000-case controlled evaluation in Section B.6. We compared complete settings rather than tuning each number alone (a higher semantic weight, for example, was tested together with a compatible maximum move and smoothing strength). A candidate first had to pass the mesh-safety checks in every accepted case. Among the safe candidates, we preferred the one with better surface fit, boundary coverage, or exterior semantic agreement. A candidate was rejected if it failed any mesh-safety or improvement gate: a face-flip, edge-stretch, surface-distance, or semantic regression beyond tolerance, or a semantic or polish update without the required improvement. The thresholds are given in Section~B.5.2.

The template and the three deformation stages were selected separately, in the order in which they are used; the template comparison is in Section B.1. The semantic stage had its own fixed development set of 191 strict-clean cases (the template comparison in Section B.1 used a separate 193-case set), with the same template, target mesh, and case list for every candidate. The later 453-case replay was a stability check, not a new search. The final values are in Tables \ref{tab:s29} and \ref{tab:s30}.

\paragraph{B.5.1 Final coarse and geometry settings}

\begin{table}[!htbp]
\centering
\small
\begin{tabular}{@{}
  >{\raggedright\arraybackslash}m{(\linewidth - 2\tabcolsep) * \real{0.55000}}
  >{\centering\arraybackslash}m{(\linewidth - 2\tabcolsep) * \real{0.45000}}@{}}
\toprule
\sitabletexthead{Parameter} &
\sitablehead{Value} \\
\midrule
\multicolumn{2}{@{}l}{\textbf{Coarse alignment}} \\
Affine iterations & 8 \\
Warm-up deformation iterations & 8 \\
Attraction weight & 0.08 \\
Smoothing weight & 0.45 \\
\addlinespace[2pt]
\multicolumn{2}{@{}l}{\textbf{Locally smooth geometry solve}} \\
Pass iterations & 3 / 3 / 2 / 3 \\
Position weights & 0.70 / 1.00 / 1.15 / 0.90 \\
Shape weights & 6.0 / 4.5 / 4.0 / 5.0 \\
Deformation weights & 5.0 / 4.0 / 3.5 / 4.5 \\
\addlinespace[2pt]
\multicolumn{2}{@{}l}{\textbf{Coverage}} \\
Per-pass weights & 0.12 / 0.25 / 0.35 / 0.55 \\
Global coverage weight & 0.70 \\
Segment coverage weight & 0.10 \\
\addlinespace[2pt]
\multicolumn{2}{@{}l}{\textbf{Geometry solver}} \\
Step size & 1.0 \\
LSQR iteration limit & 120 \\
Sampled points / case & 16,384 \\
\bottomrule
\end{tabular}
\caption{Final coarse-alignment and geometry-solver settings.}\label{tab:s29}
\end{table}

Here a \emph{position weight} pulls the template toward the target
surface; a \emph{shape weight} keeps the local liver shape smooth; a
\emph{deformation weight} discourages neighbouring vertices from moving
very differently; and a \emph{coverage weight} gives extra attention to
target areas the template has not yet reached. The four slash-separated
values correspond, in order, to the four geometry passes. LSQR is the
numerical solver that finds the joint smooth vertex update (iteration
limit 120); these weights are relative coefficients inside one solver,
not distances in millimetres.

\paragraph{B.5.2 Final semantic and polish settings}

\begin{table}[!htbp]
\centering
\small
\begin{tabular}{@{}
  >{\raggedright\arraybackslash}m{(\linewidth - 2\tabcolsep) * \real{0.48000}}
  >{\centering\arraybackslash}m{(\linewidth - 2\tabcolsep) * \real{0.52000}}@{}}
\toprule
\sitabletexthead{Parameter} &
\sitablehead{Value} \\
\midrule
\multicolumn{2}{@{}l}{\textbf{First semantic pass}} \\
Core / boundary weights & 0.060 / 0.050 \\
Maximum moves \mbox{(mm)} & 1.8 / 1.5 \\
Smoothing weight & 0.018 \\
Exterior points / segment & 4,096 \\
\addlinespace[2pt]
\multicolumn{2}{@{}l}{\textbf{Adaptive semantic pass}} \\
Core / boundary weights & 0.066 / 0.046 \\
Maximum moves \mbox{(mm)} & 1.8 / 1.3 \\
Smoothing weight & 0.016 \\
Exterior points / segment & 4,096 \\
\addlinespace[2pt]
\multicolumn{2}{@{}l}{\textbf{Adaptive regional multipliers}} \\
Core & S3--S4: 1.12; S5--S8: 1.08 \\
Boundary & S3--S4, S5--S6, \mbox{S7--S8: 1.12} \\
All other weights & 1.00 \\
\addlinespace[2pt]
\multicolumn{2}{@{}l}{\textbf{Polish}} \\
Iterations & 3 \\
Maximum move \mbox{(mm)} & 0.3 \\
Point-to-plane weight & 0.045 \\
Nearest-surface weight & 0.018 \\
Signed-bias weight & 0.006 \\
Tangent damping & 0.55 \\
Smoothing weight & 0.010 \\
\bottomrule
\end{tabular}
\caption{Final semantic-update and surface-polish settings.}\label{tab:s30}
\end{table}

The \emph{core weight} and \emph{boundary weight} control how strongly a
permitted template vertex is pulled toward its matched semantic target;
the maximum move is a hard cap in millimetres for one semantic update.
The regional multipliers apply only to the named segments or pairs
(every other keeps 1.00), so the selective pass adds weight only there
while using stricter evidence thresholds---not a globally stronger pull. For the final polish, the
\emph{point-to-plane weight} moves a vertex along the target surface
normal; the \emph{nearest-surface weight} uses the nearest point on the
target surface; and the \emph{signed-bias weight} corrects a small
systematic inside/outside offset. \emph{Tangent damping} reduces movement
along the surface, where it is less useful for reducing surface distance.
Every proposed move is capped at 0.30 mm and smoothed once before quality
control.

The same acceptance limits apply after each semantic pass: ASSD may rise
by at most 0.05 mm, HD95 by at most 0.20 mm, and exterior semantic
consistency may fall by at most 0.003. The 95th-percentile edge stretch
must be at most 1.35 and the face-flip rate at most 0.001; during polish
the edge-stretch limit is 1.45 and all other limits are unchanged. A
semantic candidate must also improve at least one of ASSD, HD95, or
boundary coverage; a polish candidate must improve ASSD by at least
0.012 mm. These requirements implement the rollback rule in Section B.4.

The registration itself is deterministic once the input mesh and settings
are fixed. Where surface points are sampled, the seeds are fixed (23 for
target sampling and 43 for template sampling), so each final registration
was run once per case. The controlled evaluator used 32,768 fixed surface
samples per case; confidence intervals were obtained by paired case-level
bootstrap as defined in Section F.

\subsubsection*{B.6 Evaluation}\label{b.6-controlled-1000-case-benchmark}

\paragraph{Controlled 1,000-case benchmark}

We evaluated the final method on 1,000 strict-clean AbdomenAtlas cases.
Every method used the same target mesh and the same evaluator: 32,768
bidirectional surface samples per case and 2,048 exterior semantic samples
per Couinaud segment. Table \ref{tab:s31} reports the controlled comparison between
geometry-only registration and final SA-DMR on these 1,000 cases; the
production-scale results below use a different, smaller evaluation sample
and are reported separately.

\begin{table*}[!t]
\centering
\small
\setlength{\tabcolsep}{3pt}
\begin{tabular}{@{}
  >{\raggedright\arraybackslash}m{(\linewidth - 12\tabcolsep) * \real{0.22000}}
  >{\centering\arraybackslash}m{(\linewidth - 12\tabcolsep) * \real{0.13000}}
  >{\centering\arraybackslash}m{(\linewidth - 12\tabcolsep) * \real{0.13000}}
  >{\centering\arraybackslash}m{(\linewidth - 12\tabcolsep) * \real{0.13000}}
  >{\centering\arraybackslash}m{(\linewidth - 12\tabcolsep) * \real{0.13000}}
  >{\centering\arraybackslash}m{(\linewidth - 12\tabcolsep) * \real{0.13000}}
  >{\centering\arraybackslash}m{(\linewidth - 12\tabcolsep) * \real{0.13000}}@{}}
\toprule
\sitabletexthead{Method} &
\sitablehead{ASSD} &
\sitablehead{HD95} &
\sitablehead{HD95 p90} &
\sitablehead{T\(\rightarrow\)S p95} &
\sitablehead{Semantic} &
\sitablehead{Tail \textgreater15 / \textgreater20} \\
\midrule
Similarity ICP & 5.968 & 20.364 & 30.115 & 19.797 & 0.8014 & 767 / 423 \\
Affine & 5.284 & 18.943 & 28.885 & 18.634 & 0.8036 & 668 / 324 \\
Surface fit & 3.725 & 15.801 & 26.246 & 15.782 & 0.8108 & 408 / 205 \\
LDSM-style & 2.295 & 12.397 & 21.989 & 12.393 & 0.8131 & 241 / 124 \\
LDSM-style+cov. & 2.258 & 12.251 & 21.750 & 12.247 & 0.8131 & 234 / 122 \\
Anatomy backbone & 1.849 & 8.258 & 12.311 & 8.256 & 0.8448 & 49 / 16 \\
+ Core targets & 1.841 & 8.244 & 12.311 & 8.242 & 0.8451 & 48 / 16 \\
+ Boundary targets & 1.830 & 8.233 & 12.278 & 8.230 & 0.8455 & 48 / 16 \\
+ Selective refinement & 1.809 & 8.202 & 12.236 & 8.200 & 0.8463 & 47 / 16 \\
+ Nearest-point + polish & 1.730 & 7.976 & 12.155 & 7.973 & 0.8463 & 45 / 16 \\
\textbf{SA-DMR} & \textbf{1.714} & \textbf{7.950} & \textbf{12.167} & \textbf{7.947} & \textbf{0.8472} & \textbf{45 / 16} \\
\bottomrule
\end{tabular}
\caption{Controlled 1,000-case comparison of geometry-only registration and SA-DMR.}\label{tab:s31}
\end{table*}

Paired bootstrap against the strongest geometry-only baseline
(``LDSM-style+cov.'') gives the paired 95\% intervals in
Table \ref{tab:s32}:

\begin{table*}[!t]
\centering
\small
\setlength{\tabcolsep}{3pt}
\begin{tabular}{@{}
  >{\raggedright\arraybackslash}m{(\linewidth - 8\tabcolsep) * \real{0.20000}}
  >{\centering\arraybackslash}m{(\linewidth - 8\tabcolsep) * \real{0.13000}}
  >{\centering\arraybackslash}m{(\linewidth - 8\tabcolsep) * \real{0.13000}}
  >{\centering\arraybackslash}m{(\linewidth - 8\tabcolsep) * \real{0.37000}}
  >{\centering\arraybackslash}m{(\linewidth - 8\tabcolsep) * \real{0.17000}}@{}}
\toprule
\sitabletexthead{Metric} &
\sitablehead{Geometry} &
\sitablehead{SA-DMR} &
\sitablehead{Change \mbox{(paired 95\% CI)}} &
\sitablehead{Improved cases} \\
\midrule
ASSD & 2.258 & 1.714 & -0.543 {[}-0.576, -0.512{]} & 98.2\% \\
HD95 & 12.251 & 7.950 & -4.301 {[}-4.598, -4.008{]} & 96.5\% \\
T\(\rightarrow\)S p95 & 12.247 & 7.947 & -4.300 {[}-4.598, -4.007{]} & 96.4\% \\
\mbox{Semantic consistency} & 0.8131 & 0.8472 & +0.0341 {[}+0.0321, +0.0362{]} & 92.6\% \\
\bottomrule
\end{tabular}
\caption{Paired bootstrap comparison against the strongest geometry-only baseline.}\label{tab:s32}
\end{table*}

Of 234 geometry-only cases above 15 mm HD95, 189 move below or equal to
15 mm under final SA-DMR, with no new above-15-mm case. Of 122
geometry-only cases above 20 mm HD95, 106 are resolved, again with no new
above-20-mm case.

The stage sequence separates the main anatomy-aware effect from the
later, guarded refinements. The anatomy-aware backbone already includes
segment-assisted coarse alignment and segment-aware coverage, so it
accounts for most of the gain; the later semantic, polish, and solver
rows of Table~\ref{tab:s31} show a modest final correction, not the
source of the full improvement. The valid end-to-end comparison is
therefore the best geometry-only fit versus final SA-DMR.

\paragraph{Full-scale cross-source summary}

We then ran the frozen production chain on both strict-clean cohorts (453 TotalSegmentator and 8,028 AbdomenAtlas cases) with each of the two semantic solvers, nearest-point and locally smooth. With the locally smooth solver, ASSD is 1.982 and 2.031~mm, HD95 is 8.249 and 8.290~mm, and exterior semantic consistency is 0.848 on both cohorts, so the two cohorts differ by only 0.049~mm ASSD, 0.041~mm HD95, and 0.0002 in consistency. Compared with the nearest-point solver, it lowers ASSD and HD95 slightly (by 0.016--0.021~mm and 0.028--0.043~mm), but fewer of its semantic updates pass the quality check (88\% and 83\% versus 99\% and 96\%).

\paragraph{Regional tails and failure cases}

Right-lobe exterior regional errors improve under final SA-DMR but remain
the main tail failure mode (Table \ref{tab:s35}):

\begin{table}[!htbp]
\centering
\small
\setlength{\tabcolsep}{3pt}
\begin{tabular}{@{}
  >{\raggedright\arraybackslash}m{(\linewidth - 8\tabcolsep) * \real{0.22000}}
  >{\centering\arraybackslash}m{(\linewidth - 8\tabcolsep) * \real{0.22000}}
  >{\centering\arraybackslash}m{(\linewidth - 8\tabcolsep) * \real{0.21000}}
  >{\centering\arraybackslash}m{(\linewidth - 8\tabcolsep) * \real{0.13000}}
  >{\centering\arraybackslash}m{(\linewidth - 8\tabcolsep) * \real{0.22000}}@{}}
\toprule
\sitabletexthead{Exterior\\regional\\distance} &
\sitablehead{Best geometry-only fit} &
\sitablehead{Final SA-DMR} &
\sitablehead{Delta} &
\sitablehead{SA-DMR improves cases} \\
\midrule
S5 & 6.937 & 5.958 & -0.979 & 92.3\% \\
S6 & 6.550 & 5.633 & -0.918 & 93.7\% \\
S7 & 7.296 & 6.893 & -0.403 & 82.5\% \\
S8 & 7.920 & 7.444 & -0.476 & 82.9\% \\
\bottomrule
\end{tabular}
\caption{Regional error tails and failure cases under final SA-DMR.}\label{tab:s35}
\end{table}

S8 remains the worst exterior regional error, followed by S7. Sixteen
final SA-DMR cases remain above 20 mm HD95. These cases are treated as
remaining failure examples, not as solved outliers.

\subsection*{C. CaLM-Liver Representation and
Reconstruction}\label{c.-calm-liver-representation-and-reconstruction}

This section reports the audits behind the two structural claims of
CaLM-Liver. The first claim is that the three basis blocks form a
direct sum. The second is that the eight segment blocks act only on
their own vertices. Whole-liver reconstruction fidelity is reported in
the main paper. Posterior inference is tested in Section D.

\subsubsection*{C.1 Cohort, Canonical Frame, and
Representation}\label{c.1-cohort-canonical-frame-and-representation}

The shape-learning cohort is screened from the 8,481-case SA-DMR
fixed-topology pool into 7,491 eligible cases, split by patient into
6,168 training and 1,323 locked held-out meshes; the held-out set was
never used to choose any setting. All eligible meshes share vertices,
faces, and Couinaud labels. We align the training meshes to a consensus
liver by mass-weighted rigid alignment using rotation and translation
only, stack each mesh into \(\mathbf v\in\mathbb R^{3N}\), and weight
vertex \(j\) by its area \(m_j>0\) to form the mass matrix
\(M_3=\operatorname{diag}(m_1,m_1,m_1,\ldots,m_N,m_N,m_N)\) (the
\(M\otimes I_3\) of the main paper), normalized to sum one.

CaLM-Liver represents each mesh as
\[
\mathbf v=\bar{\mathbf v}
+B_{\mathrm{couinaud}}\boldsymbol\eta
+B_g\boldsymbol\beta_g
+B_{\mathrm{res}}^{\perp}\boldsymbol\zeta .
\]
The three blocks hold 56, 50, and 44 coordinates, for 150 in total.
The segment block gives seven coordinates to each Couinaud segment.
The blocks are built segment first (Table \ref{tab:s38}). Complete-mesh
coefficients are then read by area-weighted least-squares projection
onto the combined basis.

\begin{table*}[!t]
\centering
\small
\begin{tabular}{@{}
  >{\raggedright\arraybackslash}m{(\linewidth - 4\tabcolsep) * \real{0.18000}}
  >{\raggedright\arraybackslash}m{(\linewidth - 4\tabcolsep) * \real{0.53000}}
  >{\raggedright\arraybackslash}m{(\linewidth - 4\tabcolsep) * \real{0.29000}}@{}}
\toprule
\sitabletexthead{Stage} &
\sitabletexthead{Output} &
\sitabletexthead{Purpose} \\
\midrule
1. Mean & Rigid alignment; compute \(\bar{\mathbf v}\). & Remove patient pose. \\
\addlinespace[3.5pt]
2. Segment blocks & For each segment \(r\), PCA inside its segment support; keep seven directions; orthonormalize under \(M_3\). & Give every segment its own control. \\
\addlinespace[3.5pt]
3. Global & Mass-weighted PCA of the remaining residual; retain 50 directions \(B_g\). & Capture whole-liver variation. \\
\addlinespace[3.5pt]
4. Residual & PCA of the remaining residual; retain 44 directions and orthogonalize to the first two blocks. & Retain residual surface detail. \\
\bottomrule
\end{tabular}
\caption{Segment-first construction of the segment, global, and
residual blocks.}\label{tab:s38}
\end{table*}

\subsubsection*{C.2 Direct-Sum Identifiability
Audit}\label{c.2-direct-sum-identifiability-audit}

The three blocks are mutually orthogonal under \(M_3\) (the direct-sum
condition of the main paper). Table \ref{tab:s41} reports the audit:
block sizes, the mass-metric cross-Gram terms, the self-Gram deviation,
the segment-block energy inside and outside its owner, and the variance
share of each block. The cross-Gram, self-Gram, and support rows are
properties of the fitted basis and hold exactly for any mesh. The
block-energy and variance rows are cohort averages.

\begin{table*}[!t]
\centering
\small
\begin{tabular}{@{}
  >{\raggedright\arraybackslash}m{(\linewidth - 2\tabcolsep) * \real{0.70000}}
  >{\centering\arraybackslash}m{(\linewidth - 2\tabcolsep) * \real{0.30000}}@{}}
\toprule
\sitabletexthead{Audit} &
\sitablehead{Value} \\
\midrule
Coordinates \mbox{(segment / global / residual)} & 56 / 50 / 44 \\
Effective degrees of freedom & 150 \\
Maximum cross-Gram over all block pairs, \(\max\lvert B_a^\top M_3B_b\rvert\) & \(1.3\times10^{-16}\) \\
Maximum self-Gram deviation from the identity & \(1.9\times10^{-15}\) \\
Mean segment-block energy inside its owner & 1.000 \\
Minimum segment-block energy inside its owner & 1.000 \\
Segment-block displacement outside its owner & \(8.4\times10^{-17}\)~mm \\
Variance share, segment / global / residual & 80.1 / 7.6 / 7.1 \% \\
Variance share of the segment blocks if the global basis is built first & 11.9 \% \\
\bottomrule
\end{tabular}
\caption{Direct-sum audit under the mesh mass metric.}\label{tab:s41}
\end{table*}

The cross-block terms sit at numerical precision. The 150 coordinates
therefore admit a single allocation, not competing explanations. The
segment block is also exactly supported. Each of its 56 directions is
zero on vertices outside its owner, so an edit inside one segment
cannot move another segment. This supports canonical projection for
complete meshes. It does not mean that a local patch identifies all 150
coordinates.

\subsubsection*{C.3 Owner-Local
Control}\label{c.3-owner-local-control}

For each of the 56 segment directions we apply a fixed \(\pm2\sigma\)
change around the mean liver, where \(\sigma\) is the training-set
standard deviation of that coefficient. For a direction owned by
segment \(r\), its owner-energy fraction is
\[
e_r
=
\frac{\sum_{j\in S_r}m_j\|\Delta\mathbf v_j\|_2^2}
{\sum_{j=1}^{N}m_j\|\Delta\mathbf v_j\|_2^2},
\]
where \(\Delta\mathbf v_j\) is the displacement of vertex \(j\) and
\(S_r\) the vertices carrying owner label \(r\); a value near one means
most edit energy lies in the intended segment. Table~\ref{tab:s41} reports the result: every segment control stays inside its own segment. The owner energy is one to numerical precision, and the far-field displacement is below \(10^{-16}\)~mm. Locality is a property of the support, not an averaged error.

A 150D global PCA basis can also be searched for the 7D subspace that
puts the most energy in one segment. This is the strongest alternative
we can build without restricting any support. It still leaks. Table
\ref{tab:s43} applies the same concentration measure to four types of
7D control.

\begin{table}[!htbp]
\centering
\small
\begin{tabular}{@{}
  >{\raggedright\arraybackslash}m{(\linewidth - 2\tabcolsep) * \real{0.57000}}
  >{\centering\arraybackslash}m{(\linewidth - 2\tabcolsep) * \real{0.43000}}@{}}
\toprule
\sitabletexthead{7D control, averaged\\over the eight segments} &
\sitablehead{Mean energy outside the named segment} \\
\midrule
CaLM segment block & below \(10^{-13}\) \\
Most concentrated 7D subspace of a 150D global PCA basis & 13.2\% \mbox{(6.7 to 21.8\%)} \\
Leading seven global PCA modes, ranked by segment energy & 77.4\% \mbox{(74.4 to 83.8\%)} \\
Random 7D subspace & 88.0\% \mbox{(79.8 to 97.4\%)} \\
\bottomrule
\end{tabular}
\caption{Leakage of 7D controls under independent segment labels.}\label{tab:s43}
\end{table}

The comparison separates two things that are easy to confuse. A global
basis can be made fairly concentrated, and the best 7D subspace reaches
a 13.2\% leak. But the leak is never zero. Small linear dimension alone
does not give anatomical ownership. Ownership comes from restricting the
support to the segment.

We also rotated the basis across blocks. We used three fixed rotations
(seeds 20261109, 20261110, 20261111). Each rotation preserves the full
shape space, the prior, and the posterior predictions. After rotation, a
naive coordinate slice no longer matches any segment. Recovering the
original subspace from the rotated basis restores the control. So the
interface is carried by the support of the basis, not by the column
order.

Finally, fitting each segment with only its own seven coordinates lowers target-segment RMSE on the held-out cases from the template baseline of 10.31~mm to 4.72~mm.

\subsection*{D. Posterior Inference and Selective
Updating}\label{d.-posterior-inference-and-selective-updating}

A segment block moves only its own vertices. The joint prior over all
150 coordinates still couples the blocks statistically. This section
reports the experiments behind the posterior results in the main paper.
The first question is whether the prior can recover unobserved anatomy.
The second is whether an update can be traced and withdrawn by source.

\subsubsection*{D.1 Joint Prior and Sparse
Completion}\label{d.1-joint-prior-and-sparse-completion}

The population prior is a joint Gaussian distribution
\(\mathcal N(\boldsymbol\mu,\Sigma)\) over the 150 coordinates, learned
on the 6,168 training cases only. On each of the 1,323 held-out cases we
observe 10\% of the surface vertices. With a diagonal prior, which drops
every correlation between coordinates, hidden-region RMSE is 10.32~mm.
With the full covariance \(\Sigma\) it is 5.06~mm. The gain is 5.26~mm.

This gain covers correlations inside a block and correlations between
blocks together, because the diagonal prior removes both. The next
subsection separates the cross-block part.

\subsubsection*{D.2 Cross-Block Covariance
Ablation}\label{d.2-cross-block-covariance-ablation}

We simulated five rounds of ultrasound-like slice observations on the
1,323 held-out cases. One case is one patient, and each round adds new
slices. Round 1 covers only parts of S5 and S6, so S7 is never observed
directly. Even so, the S7 segment block receives a mean update energy of
\(21.391~\mathrm{mm}^2\) through the cross-block covariance
\(\Sigma_{uo}\). Setting only the cross-group covariances to zero
removes this update. The within-block covariance, the mean, and the
observations stay unchanged.

Two cautions apply here. First, the global and residual blocks also
act inside an unobserved segment. So not all movement in S7 is
covariance-mediated by the local block. Second, the unobserved segment
is not filled in from nothing. It is updated because the blocks are
correlated in the training population.

Table \ref{tab:s45} reports the error per round. Averaged over cases and
then over the five rounds, hidden-region RMSE is 4.529~mm with the joint
prior and 6.172~mm with the ablated prior. The paired difference is
1.643~mm (95\% CI [1.593, 1.695]). Errors in the observed region move
slightly the other way, 2.125 versus 2.109~mm.

\begin{table}[!htbp]
\centering
\small
\begin{tabular}{@{}
  >{\centering\arraybackslash}m{(\linewidth - 6\tabcolsep) * \real{0.28000}}
  >{\centering\arraybackslash}m{(\linewidth - 6\tabcolsep) * \real{0.17000}}
  >{\centering\arraybackslash}m{(\linewidth - 6\tabcolsep) * \real{0.30000}}
  >{\centering\arraybackslash}m{(\linewidth - 6\tabcolsep) * \real{0.25000}}@{}}
\toprule
\sitablehead{Round} &
\sitablehead{Joint prior} &
\sitablehead{Cross-block covariance removed} &
\sitablehead{150D global PCA} \\
\midrule
1 & 6.148 & 9.378 & 6.170 \\
2 & 5.533 & 8.971 & 5.725 \\
3 & 3.997 & 4.843 & 4.004 \\
4 & 3.701 & 4.358 & 3.654 \\
5 & 3.267 & 3.310 & 3.081 \\
\midrule
Case-averaged & 4.529 & 6.172 & 4.527 \\
\bottomrule
\end{tabular}
\caption{Hidden-region RMSE (mm) over five slice rounds, 1,323 held-out cases.}\label{tab:s45}
\end{table}

CaLM-Liver leads at the sparser second round and trails at round 5 (3.267 versus 3.081~mm). The five-round averages are almost equal.

\subsubsection*{D.3 Source Ledger}\label{d.3-source-ledger}

Each update is a sum of increments, one per block. Because the blocks
are \(M_3\)-orthogonal, the displacement energy and the error change
decompose exactly over those increments. For each round we record the
displacement energy and the signed change in squared error for every
source. A positive signed value means that the update reduced the error
sum of squares. Cross terms between regions are kept, so the ledger
closes.

We sum the per-round mean values over the five rounds, then take the
share of each group. The eight segment blocks carry 72.6\% of the
displacement energy and produce 85.9\% of the error reduction. The
global and residual blocks carry 27.4\% of the energy and produce
14.1\% of the reduction. The segment increments are the more efficient
channel in this protocol.

\subsubsection*{D.4 Selective Updating}\label{d.4-selective-updating}

We tested interventions on frozen updates. The one used in the main paper is KEEP. It keeps only the increment of a nominated 7D source and discards the rest of the update, using the projector \(P=U(U^{\top}GU)^{-1}U^{\top}G\) with \(G=B^{\top}M_3B\). The first task is a localized flow on S5, over the 1,321 held-out cases with a localized S5 deformation. Table \ref{tab:s46} reports the result. Keeping only the S5 segment increment gives exactly zero displacement outside S5, by construction. Projecting onto the most concentrated 7D S5 subspace of a 150D global PCA basis still moves vertices outside S5, by 0.234~mm on average.

\begin{table}[!htbp]
\centering
\small
\setlength{\tabcolsep}{3pt}
\begin{tabular}{@{}
  >{\raggedright\arraybackslash}m{(\linewidth - 6\tabcolsep) * \real{0.33000}}
  >{\centering\arraybackslash}m{(\linewidth - 6\tabcolsep) * \real{0.17000}}
  >{\centering\arraybackslash}m{(\linewidth - 6\tabcolsep) * \real{0.24000}}
  >{\centering\arraybackslash}m{(\linewidth - 6\tabcolsep) * \real{0.26000}}@{}}
\toprule
\sitabletexthead{Task and\\method} &
\sitablehead{S5 hidden RMSE} &
\sitablehead{Outside-S5 movement} &
\sitablehead{Full-surface RMSE} \\
\midrule
Local flow, joint update & 3.146 & 4.275 & 6.200 \\
\addlinespace[1.5pt]
Local flow, keep S5 only & 3.966 & 0.000 & 4.838 \\
\addlinespace[1.5pt]
Local flow, keep 7D global PCA subspace & 3.486 & 0.234 & 4.626 \\
\midrule
Whole-liver scaling, joint update & 2.465 & 3.974 & 4.942 \\
\addlinespace[1.5pt]
Whole-liver scaling, keep S5 only & 2.801 & 0.000 & 6.143 \\
\bottomrule
\end{tabular}
\caption{Interventions on a frozen S5 update, 1,321 cases. Distances in
mm.}\label{tab:s46}
\end{table}

The zero has a price. Inside S5, keeping only the segment increment gives
3.966~mm, against 3.486~mm for the leaking global subspace. Under
whole-liver scaling, keeping only S5 gives 6.143~mm, against 4.942~mm
for the full joint update. When the deformation is global, limiting the
update to one segment hurts the whole-liver fit.

Holding the S5 coefficients at their pre-round values and re-solving the others lets the other blocks compensate: movement outside S5 rises to 4.636~mm, above the 4.275~mm of the plain joint update.

A soft far-field penalty is the weaker option. With the penalty, S5
hidden error is 3.245~mm and movement outside S5 is still 1.717~mm. Only
support restriction gives exactly zero.

\subsubsection*{D.5 Geometry Diagnostics}\label{d.5-geometry-diagnostics}

Removing far-field motion is not the same as producing a safe mesh. On a
fixed set of 16 cases with local flow, the plain joint update created
1,380.44 new contact pairs on average, measured against each case's own
initial shape. Keeping only the S5 source created 28.06 pairs on
average, and 8 of the 16 cases still formed new contacts. So the
intervention changes the geometric cost but does not remove it.

The residual contacts are the failure case we report. A segment-local
increment cannot prevent a new contact when the deformed segment reaches
a neighbour, because the intervention bounds displacement, not
collision. We make no clinical safety claim, and we do not treat a low
contact count as evidence of a usable deformation.

\subsection*{E. Context Structures Around the Liver and
Gallbladder}\label{e.-context-structures-around-the-liver-and-gallbladder}

This section gives the extended tables and protocol details behind the
perihepatic results in the main paper: context-module fitting, the
gallbladder companion state, and the controlled structural-separation
experiments deferred there.

\subsubsection*{E.1 Cohort and Context
Modules}\label{e.1-cohort-and-context-modules}

The context and gallbladder analyses use 8,304 cases (the 8,481
strict-clean hosts minus 177 whose gallbladder or context meshes, though present, were incomplete or unusable for fitting), split by patient into 5,813 training,
830 validation, and 1,661 held-out test cases. The six context
meshes---portal/splenic vein (PV), inferior vena cava (IVC), ribs R8 and
R9, and vertebrae T10 and T12---are fixed-shape proxies from one
training case; fitting can change only a module's 6D liver-relative
pose, never its shape.

\subsubsection*{E.2 Held-out Context
Fitting}\label{e.2-held-out-context-fitting}

For each module we report the liver-only pose prior, a complete-mesh diagnostic, and a partial-observation rigid update (25\% of target vertices, at most 500 points). Accuracy is the mean symmetric surface distance in mm, with the case-mean P95 in parentheses (Table \ref{tab:s48}). Every update leaves the liver and the non-target modules exactly fixed. The gain is large for ribs and vertebrae (R8 from 24.80 to 6.74~mm, T12 from 12.75 to 3.02~mm), moderate for the IVC (11.48 to 5.76~mm), and smallest for the PV (13.83 to 9.52~mm), whose branching varies most between patients. A partial observation is nearly as good as the complete mesh: the two differ by 0.2~mm or less for every module except the PV (0.77~mm).

\begin{table*}[!t]
\centering
\small
\setlength{\tabcolsep}{3pt}
\begin{tabular}{@{}
  >{\raggedright\arraybackslash}m{(\linewidth - 8\tabcolsep) * \real{0.10000}}
  >{\centering\arraybackslash}m{(\linewidth - 8\tabcolsep) * \real{0.15000}}
  >{\centering\arraybackslash}m{(\linewidth - 8\tabcolsep) * \real{0.18000}}
  >{\centering\arraybackslash}m{(\linewidth - 8\tabcolsep) * \real{0.28000}}
  >{\centering\arraybackslash}m{(\linewidth - 8\tabcolsep) * \real{0.29000}}@{}}
\toprule
\sitabletexthead{Module} &
\sitablehead{Test cases} &
\sitablehead{Liver-only prior} &
\sitablehead{Complete-observation diagnostic \mbox{(complete-mesh evaluation)}} &
\sitablehead{Partial observation \mbox{(held-out-vertex evaluation)}} \\
\midrule
PV & 1,661 & 13.83 \mbox{(24.53)} & 10.29 \mbox{(18.51)} & 9.52 \mbox{(16.75)} \\
IVC & 1,661 & 11.48 \mbox{(19.88)} & 5.95 \mbox{(9.50)} & 5.76 \mbox{(9.10)} \\
R8 & 1,661 & 24.80 \mbox{(47.07)} & 6.81 \mbox{(15.66)} & 6.74 \mbox{(16.41)} \\
R9 & 1,661 & 22.43 \mbox{(44.29)} & 4.63 \mbox{(9.39)} & 4.71 \mbox{(9.48)} \\
T10 & 1,650 & 13.87 \mbox{(29.75)} & 3.47 \mbox{(6.44)} & 3.27 \mbox{(5.88)} \\
T12 & 1,660 & 12.75 \mbox{(27.83)} & 3.11 \mbox{(4.99)} & 3.02 \mbox{(4.85)} \\
\bottomrule
\end{tabular}
\caption{Held-out accuracy of observation-local rigid context-module updates.}\label{tab:s48}
\end{table*}

\subsubsection*{E.3 Gallbladder Companion
State}\label{e.3-gallbladder-companion-state}

A liver-only host gives only a coarse placement prior. On the held-out test data, the CaLM-GB default reaches 12.38~mm Chamfer, barely 0.53~mm better than the frame-only prior (12.91~mm), and a surface-normal root-axis alternative is worse (13.36~mm); validation gives the same order (12.28, 12.77, and 13.26~mm). Adding gallbladder-specific reference information one piece at a time (Table \ref{tab:s56}) shows that the frame convention, attachment point, and root orientation each help, but the largest remaining error source is intrinsic gallbladder shape.

Table \ref{tab:s56} is an end-to-end decomposition from the raw forward pass on the test cases. It starts from 17.08~mm and ends at 2.20~mm. Its first step removes a frame-convention error in the raw forward pass, which is fixed code and not a modelling choice.

\begin{table}[!htbp]
\centering
\small
\begin{tabular}{@{}
  >{\raggedright\arraybackslash}m{(\linewidth - 4\tabcolsep) * \real{0.52000}}
  >{\centering\arraybackslash}m{(\linewidth - 4\tabcolsep) * \real{0.27000}}
  >{\centering\arraybackslash}m{(\linewidth - 4\tabcolsep) * \real{0.21000}}@{}}
\toprule
\sitabletexthead{Step} &
\sitablehead{Chamfer after \mbox{(mm)}} &
\sitablehead{Change \mbox{(mm)}} \\
\midrule
Raw forward pass & 17.08 & -- \\
Fix the frame convention & 13.36 & \(-3.72\) \\
Add the attachment point & 10.59 & \(-2.77\) \\
Add root orientation and twist & 6.71 & \(-3.88\) \\
Use the reference intrinsic shape & 2.20 & \(-4.51\) \\
\bottomrule
\end{tabular}
\caption{End-to-end decomposition of the liver-only gallbladder-host
error on test cases. Chamfer distance in mm.}\label{tab:s56}
\end{table}

The size of each drop depends on the order, so the ladder ranks levers; it does not add up a budget. Within that limit, intrinsic shape is the largest single lever (4.51~mm), then root orientation and twist (3.88~mm), the frame convention (3.72~mm), and the attachment point (2.77~mm). The attachment point is the smallest lever because it mostly translates the gallbladder, and Chamfer distance is less sensitive to a pure translation than to a shape error.

The main paper quotes these four drops (4.5, 3.9, 3.7, and 2.8~mm) as the sources of the liver-only error. They total 14.88~mm because the ladder starts from the raw forward pass (17.08~mm), not from the deployed 12.38~mm prior, and its 13.36~mm entry is a diagnostic baseline, not the deployed host. What the ladder shows is the ceiling of liver-only hosting: the liver supplies a coarse frame, and the gallbladder keeps its own attachment state and its own shape.
\subsubsection*{E.4 Shared-Latent Liver--Gallbladder
Contrast}\label{e.4-shared-latent-livergallbladder-contrast}

As the failure mode CaLM-GB is designed to avoid, we built a small BOSS-like baseline. On 190 paired cases, one shared latent fit from gallbladder vertices reconstructs the gallbladder at 4.32~mm RMSE (median 4.09; IQR 3.58--4.88), but it induces 14.01~mm mean RMS liver displacement (median 13.18; IQR 9.98--17.50; P95 22.67; maximum 38.96), because both organs share one latent coordinate. CaLM-GB updates the companion state instead, so the liver stays fixed.

\subsubsection*{E.5 Attachment Preservation and Structural
Separation}\label{e.5-attachment-preservation-and-structural-separation}

These are the controlled experiments deferred from the main paper. First, we deformed the liver with a smooth six-bump field at five strengths and measured how far the gallbladder attachment moved. With host-relative transport, the attachment error is about a quarter of the deformation size at every strength (0.76~mm at 3.00~mm, 2.93~mm at 11.99~mm). A world-fixed attachment drifts by about 1.16 times the deformation size (3.47 and 13.86~mm at the same two strengths). Second, we swept the placement and the shape parameters independently on 200 test cases (Table \ref{tab:s54}). Changing the shape moves the attachment origin by 0.0~mm and rotates its axis by 0.0 degrees, although the shape sweep itself spreads the gallbladder by 6.86~mm, so the zero cross-talk is not an artifact of a small sweep. Changing the placement alters the intrinsic shape by at most $10^{-6}$~mm.

\begin{table}[!htbp]
\centering
\small
\begin{tabular}{@{}
  >{\raggedright\arraybackslash}m{(\linewidth - 2\tabcolsep) * \real{0.60000}}
  >{\centering\arraybackslash}m{(\linewidth - 2\tabcolsep) * \real{0.40000}}@{}}
\toprule
\sitabletexthead{Test-set check \mbox{(200 cases)}} &
\sitablehead{Result} \\
\midrule
Shape \(\rightarrow\) attachment origin & 0.0 mm \\
Shape \(\rightarrow\) attachment axis & 0.0 degrees \\
Shape sweep spread & 6.86 mm \\
Placement \(\rightarrow\) shape residual & \(\leq 1.0\times10^{-6}\) mm \\
\bottomrule
\end{tabular}
\caption{Structural separation of gallbladder placement and intrinsic shape.}\label{tab:s54}
\end{table}

\subsubsection*{E.6 Limited Liver-to-Gallbladder
Predictability}\label{e.6-limited-liver-to-gallbladder-predictability}

Linear regressions from 30 liver-PCA scores explain little of the intrinsic gallbladder shape (test $R^2=0.097$, validation 0.106) and more of the attachment placement (test 0.275, validation 0.256). The liver therefore says little about gallbladder shape, which supports a separate gallbladder shape block.

\subsection*{F. Reproducibility and Statistical
Details}\label{f.-reproducibility-and-statistical-details}

This section collects rules that apply across more than one experiment.
It does not replace the method-specific settings in Sections A--E. A
reported result is always tied to a fixed data split, a final setting, a
stated random source, and a case-level summary.

\subsubsection*{F.1 What counts as one
result}\label{f.1-what-counts-as-one-result}

The statistical unit is a patient case, not a mesh vertex, triangle, or surface sample. When a patient has eight Couinaud tasks, we keep the eight together when estimating uncertainty. Final runs are deterministic, so we do not repeat them to get a standard deviation; uncertainty comes from the variation across cases.

\subsubsection*{F.2 Shared metric
definitions}\label{f.2-shared-metric-definitions}

All geometric distances are in millimetres. For two sampled surfaces
\(A\) and \(B\), let \(d(a,B)\) be the distance from point \(a\) to its
nearest point on \(B\). The average symmetric surface distance is

\[
\operatorname{ASSD}(A,B)=
\frac{1}{2}
\left[
\frac{1}{|A|}\sum_{a\in A}d(a,B)+
\frac{1}{|B|}\sum_{b\in B}d(b,A)
\right].
\]

HD95 is the 95th percentile of the same bidirectional point-to-surface
distances. T\(\rightarrow\)S p95 is the 95th percentile only from the
template to the source surface. Thus ASSD describes typical surface
agreement, whereas the two percentile measures expose larger local
errors.

When a table reports a median, IQR, P95, or maximum, that quantity is
first calculated across the per-case values. It is not pooled across all
mesh points from all cases.

\subsubsection*{F.3 Data splits and frozen
decisions}\label{f.3-data-splits-and-frozen-decisions}

We split by patient before model fitting. A held-out case was never used
to choose a template topology, basis size, reconstruction threshold,
observation pattern, or safety gate.

The three experiments use patient-level splits. The shape-learning split
is made before any model fitting: 6,168 training cases and 1,323 held-out
cases, and no patient is in both. The 1,000-case SA-DMR benchmark is a
controlled per-case method comparison. Every method sees the same case,
the same template, and the same metrics, and no benchmark result is used
to set any parameter. The 8,481-case run is a production-scale check of
acceptance and cross-source consistency, not a shape-learning result. The
CaLM-Liver and posterior test set is locked and evaluated once, after the
representation and the prior are frozen.

\subsubsection*{F.4 Hyperparameter selection and final
configurations}\label{f.4-hyperparameter-selection-and-final-configurations}

Candidate ranges are reported next to the method they belong to, because their meaning depends on that method. No setting was changed after its final test was opened. The sparse-completion operator was frozen before held-out evaluation.

\subsubsection*{F.5 Randomness, repeated runs, and
uncertainty}\label{f.5-randomness-repeated-runs-and-uncertainty}

The final preprocessing, SA-DMR registration, complete-surface CaLM-Liver reconstruction, sparse completion, and context-module fitting are deterministic once their input and final settings are fixed. The remaining random sources are as follows. The patient-level split uses seed 20260721. SA-DMR samples target and template surface points with seeds 23 and 43. The paired bootstrap for reconstruction and completion uses seed 20260723, and the one for selective updating uses seed 20261109. In the gallbladder studies, the controlled deformation uses seed \(1000003+i\) for case \(i\), and the oracle observation subset uses seed \(20260723+i\). The Optuna search for mesh reconstruction was not seeded (Section~A.6).

For paired comparisons, we resample complete cases with replacement. In
sparse completion, all eight owner tasks of a resampled patient stay
together. The 95\% confidence interval is the 2.5th to 97.5th percentile
of the resulting case-mean draws. Reconstruction and completion
intervals use 2,000 draws. The selective-updating interval uses 1,000
draws. We do not use a vertex-level
\(p\) value because vertices within one liver are not independent
observations.

\subsubsection*{F.6 Computing environment and reproducibility
boundary}\label{f.6-computing-environment-and-reproducibility-boundary}

The hardware and software are listed in the Reproducibility Statement. We do not report a runtime, because runtime is not an accuracy endpoint here and depends on surface size, device, and parallelism. Reproduction is judged by recovering the stated cohorts, settings, case-level metrics, and uncertainty summaries, not by wall-clock time or byte-identical meshes.

\subsection*{G. Limitations, Future Work, and Declarations}\label{g.-additional-evidence-failure-modes-and-required-declarations}

This final section states the limitations of the current evidence, the work they point to, and the data, ethics, and availability information.

\subsubsection*{G.1 Limitations and Future Work}\label{g.1-limitations-and-future-work}

Our studies use automatic segmentations, controlled deformations, and oracle observation subsets. The next step is to run the same operators on real partial scans and acquisition noise, with exterior Couinaud labels checked against a hand-labelled set. A local patch cannot identify all 150 coordinates, so sparse completion relies on the joint prior rather than a free local fit. Applying CaLM to longitudinal and intraoperative settings, and extending the context modules beyond rigid pose, follow from the same construction. We will release the model and its forward code, as described in the Reproducibility Statement.

\subsubsection*{G.2 Data and material
availability}\label{g.3-data-and-material-availability}

The original CT data are the
717 TotalSegmentator cases and 9,136 AbdomenAtlas cases described in
A.1. They are obtained from the public sources below under the terms set
by their providers:

\begin{itemize}
\tightlist
\item
  TotalSegmentator collection on Hugging Face
  \url{https://huggingface.co/datasets/mrmrx/CADS-dataset/tree/main/0037_totalsegmentator}
\item
  AbdomenAtlas public release
  \url{https://github.com/MrGiovanni/AbdomenAtlas}
\end{itemize}

Derived meshes, fixed-topology hosts, data splits, and trained
representations are derived from these source data. Their public release
must respect the source-data terms. This supplement therefore does not
assume that every derived file can be freely redistributed.

The Reproducibility Statement below lists what we will release.

\subsubsection*{G.3 Ethics, privacy, and data
use}\label{g.4-ethics-privacy-and-data-use}

This study performed no new participant recruitment, clinical
intervention, or prospective data collection. It analysed public CT
datasets under the access terms provided with those datasets. No direct
patient identifiers were used in the analyses or figures in this
manuscript.

The study was conducted in accordance with the applicable institutional
data-governance requirements. Identifying institutional details are
withheld for double-blind review.

\subsection*{Reproducibility Statement}\label{reproducibility-statement}

For each final experiment, we report the data split, final settings, random source, number of runs, and metric. Hyperparameter ranges and selection rules sit next to the method they belong to, and Section F gives the definitions shared across experiments.

\paragraph{Open release.}
Upon publication, we will release the CaLM model and its forward (inference) code at \url{https://github.com/MiliLab/CaLM} under a research-use license. The model release includes the Couinaud-labelled template, the three shape bases ($B_{\mathrm{couinaud}}$, $B_g$, $B_{\mathrm{res}}^{\perp}$) with the joint Gaussian prior, and the gallbladder and perihepatic context modules. The forward code covers sparse completion, whole-liver reconstruction, selective (KEEP) updating, and context-module fitting, and comes with documented dependencies and the entry points for the reported evaluations. The data splits, final settings, and random seeds are given in this supplement. The release does not include the original CT scans, which remain available from the public sources in Section~G.2. Derived meshes are released only where the source-data terms permit.

\subsubsection*{Hardware and software environment}\label{hardware-and-software-environment}

All experiments ran on Ubuntu 24.04 LTS with Intel Xeon Platinum 8473C / 8480C CPUs, 360~GiB of usable memory, and NVIDIA GeForce RTX 5090 GPUs (32,607~MiB each), using CUDA 12.8 and NVIDIA driver 580.82.07--590.48.01. All segmentation runs used a GPU. Experiments used different numbers of CPU cores and GPUs. We used one Conda environment (\texttt{LiverPar}) with Python 3.10.12, TotalSegmentator 2.13.0, PyTorch 2.11.0.dev20260110+cu128, NumPy 2.2.6, SciPy 1.15.3, NiBabel 5.3.3, scikit-image 0.25.2, PyMeshLab 2025.7.post1, Trimesh 4.12.2, CuPy 14.1.1, Optuna 4.9.0, scikit-learn 1.7.2, and pandas 2.3.3.